\documentclass[12pt,onecolumn]{IEEEtran}
\usepackage[utf8]{inputenc}
\usepackage[T1]{fontenc}
\usepackage{amsmath,amssymb,amsthm,bm}
\usepackage{mathtools}
\usepackage{xfrac}
\usepackage{array,tabularx}
\usepackage[noadjust]{cite}
\usepackage{booktabs}
\usepackage{float}
\usepackage{needspace}
\usepackage[mathscr]{eucal}
\usepackage[colorlinks=true,allcolors=blue]{hyperref}
\usepackage[capitalise,noabbrev,nameinlink]{cleveref}

\newtheorem{theorem}{Theorem}
\newtheorem{lemma}{Lemma}
\newtheorem{definition}{Definition}
\newtheorem{remark}{Remark}

\newtheorem{corollary}{Corollary}

\newtheorem{example}{Example}

\newcommand{\F}{\mathbb{F}}
\newcommand{\Z}{\mathbb{Z}}
\newcommand{\wt}{\operatorname{wt}}

\DeclareMathOperator{\ord}{ord}
\DeclareMathOperator{\lcm}{lcm}

\begin{document}

\title{Binary Self-Dual Cyclic Codes with Large Minimum Distance}
\author{Jinjiao Xu and Weijun Fang
\thanks{This work was supported in part by the National Key Research and
Development Program of China under Grant No.
2022YFA1004900, in part by the National Natural Science Foundation of
China under Grant 62571301, and in part by the Shandong Provincial Natural
Science Foundation under Grant ZR2025QA05.
\textit{(Corresponding author: Weijun Fang.)}}%
\thanks{Jinjiao Xu and Weijun Fang are with the State Key Laboratory of Cryptography and
Digital Economy Security, the Key Laboratory of Cryptologic Technology
and Information Security, Ministry of Education, and the School of Cyber
Science and Technology, Shandong University, Qingdao 266237, China
(e-mail: xu\_jjiao@163.com; fwj@sdu.edu.cn).}%
}

\maketitle

\begin{abstract}
A fundamental problem in coding theory is to construct binary cyclic
codes for which both the minimum distance and the dual distance are
large. Binary self-dual cyclic codes, whose algebraic structure is of
independent interest, provide a natural setting for this problem
because their minimum and dual distances coincide. Several recent
constructions of such codes meet or exceed the square-root bound on
the minimum distance. In this paper, we present three new constructions
of binary self-dual cyclic codes with parameters $[N,N/2,d]$.
First, for every sufficiently large odd integer $m$, we construct
a binary self-dual cyclic code of length $N=2(2^m-1)$ with
$d\ge 2\sqrt{N}-N^{1/4}$. The resulting lower bound is asymptotic
to $2\sqrt{N}$, compared with $\sqrt{2N}$ for several earlier
constructions and $\frac32\sqrt{N}$ for a more recent construction.
Second, we construct an infinite family of binary self-dual cyclic
codes of length $N=2\ell(2^m-1)$ with $d>N^{2/3}/8$, where both
$m$ and $\ell$ are powers of three.
For this family, $d/\sqrt{N}\to\infty$ as $N\to\infty$. Finally, for every odd integer
$m\ge3$, we recursively construct a binary self-dual cyclic code of
length $N=2(2^m-1)$ with $d>\frac18 N^{1-\varphi(m)/m}$, where $\varphi$ is
Euler's totient function. In particular, for every fixed
$\epsilon>0$, there is an arithmetic progression of odd integers
$m$ such that $d\ge N^{1-\epsilon}$ for all sufficiently large
$m$ in the progression.
\end{abstract}


\section{Introduction}
Let \(\mathbb F_q\) denote the finite field with \(q\) elements, where
\(q\) is a prime power. Let \(\mathbb F_q^n\) be the \(n\)-dimensional
vector space over \(\mathbb F_q\). The Hamming weight
\(\operatorname{wt}(\mathbf a)\) of a vector
\(\mathbf a=(a_0,a_1,\ldots,a_{n-1})\in\mathbb F_q^n\) is the
cardinality of the set
\(\operatorname{supp}(\mathbf a)=\{0\le i\le n-1:a_i\ne0\}\).
The Hamming distance between \(\mathbf a\) and \(\mathbf b\)
is \(d(\mathbf a,\mathbf b)=
\operatorname{wt}(\mathbf a-\mathbf b)\). For a code
\(\mathcal C\subseteq\mathbb F_q^n\), the minimum Hamming distance of
\(\mathcal C\) is defined as
\[
d=\min_{\mathbf a\ne\mathbf b}
\{d(\mathbf a,\mathbf b):\mathbf a,\mathbf b\in\mathcal C\}.
\]

Let \(n\) and \(k\) be positive integers satisfying \(k\le n\).
A linear code \(\mathcal C\) over \(\mathbb F_q\) with parameters
\([n,k,d]\) is a \(k\)-dimensional linear subspace of \(\mathbb F_q^n\)
with minimum Hamming distance \(d\). Its dual code, denoted by
\(\mathcal C^\perp\), is defined as
\[
\mathcal C^\perp
=\{\mathbf b\in\mathbb F_q^n:
  \mathbf b\mathbf c^{\top}=0\text{ for all }\mathbf c\in\mathcal C\},
\]
where \(\mathbf b\mathbf c^{\top}=\sum_{i=0}^{n-1}b_ic_i\) denotes the
Euclidean inner product of \(\mathbf b\) and \(\mathbf c\).
The minimum distance of \(\mathcal C^\perp\), denoted by \(d^\perp\),
is called the \emph{dual distance} of \(\mathcal C\).
The code \(\mathcal C\) is said to be \emph{self-dual} if
\(\mathcal C=\mathcal C^\perp\).
Since \(\dim(\mathcal C)+\dim(\mathcal C^\perp)=n\), every self-dual
code has even length \(n\) and dimension \(n/2\).
Moreover, its minimum and dual distances coincide, i.e.,
\(d=d^\perp\).

Cyclic codes, introduced by Prange~\cite{Prange}, are among the most
extensively studied classes of linear codes owing to their rich
algebraic structure and practical applications. A linear code
\(\mathcal C\subseteq\mathbb F_q^n\) is said to be \emph{cyclic} if
it is invariant under cyclic shifts, i.e.,
\[
(c_0,c_1,\ldots,c_{n-1})\in\mathcal C
\quad\Longrightarrow\quad
(c_{n-1},c_0,\ldots,c_{n-2})\in\mathcal C.
\]
By identifying each vector \(\mathbf c=(c_0,c_1,\ldots,c_{n-1})\)
in \(\mathbb F_q^n\) with the polynomial
\[
c(x)=c_0+c_1x+\cdots+c_{n-1}x^{n-1}
\in\mathbb F_q[x]/\langle x^n-1\rangle,
\]
we see that a cyclic shift corresponds to multiplication
by \(x\) modulo \(x^n-1\). Under this identification, a linear code \(\mathcal C\)
is cyclic if and only if it is an ideal of
\(\mathbb F_q[x]/\langle x^n-1\rangle\).
Since every ideal of this ring is principal, each cyclic code
\(\mathcal C\) can be uniquely represented as
\(\mathcal C=\langle g(x)\rangle\), where \(g(x)\) is a monic
divisor of \(x^n-1\), called the \emph{generator polynomial} of
\(\mathcal C\). Moreover, \(\dim(\mathcal C)=n-\deg g(x)\).
The polynomial \(h(x)=(x^n-1)/g(x)\) is called the \emph{check
polynomial} of \(\mathcal C\), and the roots of \(g(x)\) in an
algebraic closure of \(\mathbb F_q\) are called the \emph{zeros}
of \(\mathcal C\). The dual code \(\mathcal C^\perp\) is also
cyclic, and its generator polynomial is the monic reciprocal
polynomial of \(h(x)\), given by
\[
g^\perp(x)=h^*(x)
=\frac{x^{\deg h(x)}h(x^{-1})}{h(0)}.
\]

Binary Bose--Chaudhuri--Hocquenghem (BCH) codes were introduced
by Hocquenghem~\cite{Hocquenghem} and by Bose and
Ray-Chaudhuri~\cite{BoseRayChaudhuri}. Gorenstein and
Zierler~\cite{GorensteinZierler} later extended the construction
to arbitrary finite fields.

To define a BCH code, suppose that \(\gcd(n,q)=1\) and let
\(\ell=\operatorname{ord}_n(q)\) denote the multiplicative order of
\(q\) modulo \(n\). Let \(\alpha\) be a primitive element of
\(\mathbb F_{q^\ell}\). Then \(\beta=\alpha^{(q^\ell-1)/n}\) is
a primitive \(n\)th root of unity. For each \(i\in\mathbb Z\), let
\(m_i(x)\) denote the minimal polynomial of \(\beta^i\) over
\(\mathbb F_q\). For integers \(b\) and \(\delta\) with
\(2\le\delta\le n\), the \emph{BCH code} of length \(n\),
designed distance \(\delta\), and starting exponent \(b\) over
\(\mathbb F_q\) is the cyclic code with generator polynomial
\[
g_{(\delta,b)}(x)
=\operatorname{lcm}\bigl(m_b(x),m_{b+1}(x),\ldots,m_{b+\delta-2}(x)\bigr).
\]
In particular, the zeros of this code include the \(\delta-1\)
consecutive powers \(\beta^b,\beta^{b+1},\ldots,\beta^{b+\delta-2}\).
A BCH code is called \emph{narrow-sense} if \(b=1\) and
\emph{primitive} if \(n=q^\ell-1\).
When both conditions hold, we denote the resulting narrow-sense
primitive BCH code by \(\mathcal C_\delta\).

\subsection{Related Work}
Despite considerable progress in the study of binary cyclic
codes~\cite{ChenDing, ChenWu, ChenSunXieEtAl, ChenXie, WuSunDing, WangTangDing, XieChenDingSun},
constructing infinite families of binary $[n,(n\pm1)/2,d]$ cyclic
codes with large minimum distance $d$ for odd $n$ remains a challenge.
We briefly review several known families and include bounds
on \(d^\perp\) when available.
\begin{itemize}
\item For any prime \(n\equiv\pm1\pmod{8}\), the binary quadratic
residue code and its even-weight subcode have parameters
\([n,(n+1)/2,d]\) and \([n,(n-1)/2,d+1]\), respectively, where
\(d\ge\sqrt{n}\)~\cite{HuffmanPless}. This lower bound on \(d\)
is known as the \emph{square-root bound}.

\item For odd \(m\ge3\), the punctured binary Reed--Muller code of
order \((m-1)/2\) has parameters
\([2^m-1,2^{m-1},2^{(m+1)/2}-1]\) and dual distance
\(d^\perp\ge2^{(m+1)/2}\)~\cite{AssmusKey}.

\item For distinct odd primes $n_1$ and $n_2$ satisfying
$n_i\equiv\pm1\pmod{8}$ for $i=1,2$, Ding~\cite{DingComposite}
constructed binary cyclic codes with parameters
$[n_1n_2,(n_1n_2+1)/2,d]$. For the first construction
in~\cite{DingComposite}, Xiong~\cite{XiongComposite} proved
that $d>\max\{\sqrt{n_1},\sqrt{n_2}\}$. Further results on
cyclic codes of composite length were obtained by Xiong
and Zhang~\cite{XiongZhang}.

\item For odd \(m\ge3\), Tang and Ding~\cite{TangDing} constructed
binary cyclic codes with parameters \([2^m-1,2^{m-1},d]\) satisfying
\[
d\ge 2^{(m-1)/2}+a,\qquad
d^\perp\ge 2^{(m-1)/2}+a+1,
\]
where \(a=1\) if \(m\equiv3\pmod{4}\) and \(a=3\) if
\(m\equiv1\pmod{4}\).

\item For even \(m\ge4\), Tang and Ding~\cite{TangDing} also
constructed binary cyclic codes with parameters
\([2^m-1,2^{m-1}-1,d]\) satisfying
\[
d\ge
\begin{cases}
2^{(m-2)/2}+1, & \text{if }m\equiv0\pmod{4},\\
2^{(m-4)/2}+1, & \text{if }m\equiv2\pmod{4}.
\end{cases}
\]
For $8\nmid m$, the corresponding bounds on the dual distance are
\[
d^\perp\ge
\begin{cases}
2^{(m-4)/2}+2, & \text{if }m\equiv4\pmod{8},\\
2^{(m-2)/2}+2, & \text{if }m\equiv2\pmod{4}.
\end{cases}
\]

\item For odd \(m\ge3\), Liu, Li, and Ding~\cite{LiuLiDing}
constructed two families of binary cyclic codes with parameters
\([2^m-1,2^{m-1},d]\) satisfying
\[
d\ge 2^{(m-1)/2}+a,\qquad
d^\perp\ge 2^{(m-1)/2}+a+1,
\]
where \(a=3\) if \(m\equiv\pm1\pmod{8}\) and \(a=1\) if
\(m\equiv\pm3\pmod{8}\).

\item For odd \(m\ge9\), Sun~\cite{Sun2023} constructed binary
cyclic codes with parameters \([2^m-1,2^{m-1},d]\) satisfying
\[
d\ge 3\cdot 2^{(m-1)/2}-1,\qquad
d^\perp\ge 2^{(m-1)/2}.
\]

\item For any odd prime \(m\), Sun, Li, and Ding~\cite{SunLiDing}
constructed binary BCH codes with parameters
\([2^m-1,2^{m-1},d]\) satisfying
\[
d\ge\frac{2^m-1}{m}.
\]
For \(m\ge17\), their result on the dual distance implies
\(d^\perp\ge 2^{\lfloor\log_2 m\rfloor}\).

\item Let \(p_1,p_2,\ldots,p_s\) be distinct primes and let
\(n=\prod_{i=1}^{s}(2^{p_i}-1)\).
Xie, Chen, and Yuan~\cite{XieChenYuan} constructed binary
\([n,k,d]\) cyclic codes satisfying
\[
k\ge\frac{n+1}{2},\qquad
d\ge\left\lceil\frac{n-1}{\prod_{i=1}^{s}p_i}\right\rceil.
\]
\item For even \(m\), Zheng, Fang, and Qiu~\cite{ZhengFangQiu}
constructed binary cyclic codes with parameters
\([2^m-1,2^{m-1}-1,d]\) satisfying
\[
d\ge 2^{m/2}-1,\qquad d^\perp\ge 2^{m/2}.
\]

\item For \(m\) equal to the product of two distinct primes,
Zheng, Fang, and Qiu~\cite{ZhengFangQiu} constructed two families
of binary \([2^m-1,2^{m-1},d]\) cyclic codes.
If \(m=p_1p_2\), where \(p_1<p_2\) are odd primes, then
\[
\begin{aligned}
d&\ge \left\lfloor\frac{2^m-1}{m}\right\rfloor
+\sum_{i=1}^{2}\sum_{j=1}^{2}
\left\lfloor\frac{2^{p_i}-1}{2^j m}\right\rfloor,\\
d^\perp&\ge 2^{\lfloor\log_2 m\rfloor+1}.
\end{aligned}
\]
If \(m=2p\), where \(p\) is an odd prime, then
\[
\begin{aligned}
d&\ge\frac{2^{2p}-4}{2p}
+\frac{2^p-2p-2}{4p}+1,\\
d^\perp&\ge 2^{\lfloor\log_2 m\rfloor+1}-1.
\end{aligned}
\]

\item For odd \(m\), Zheng, Fang, and Qiu~\cite{ZhengFangQiu}
also constructed binary cyclic codes with parameters
\([2^m-1,2^{m-1},d]\) satisfying
\[
d\ge 2^{(m+1)/2}-1,\qquad
d^\perp\ge 2^{(m+1)/2}.
\]
For odd \(m\ge9\), they obtained another family with the same
length and dimension satisfying
\[
d\ge 2^{(m+3)/2}-15,\qquad
d^\perp\ge 2^{(m-1)/2}.
\]
\end{itemize}

For several of these families, the lower bound on \(d\) grows
faster than \(\sqrt n\). In particular, for \(n=2^m-1\) with
\(m\) prime or the
product of two distinct primes, the constructions
in~\cite{SunLiDing,ZhengFangQiu} yield lower bounds on \(d\)
asymptotic to \(n/\log_2 n\), whereas the corresponding lower
bounds on \(d^\perp\) are only of order \(\log_2 n\).
The last two families in the list, both from~\cite{ZhengFangQiu},
illustrate a similar tradeoff. For the second family, the lower
bound on \(d\) is asymptotically twice that for the first,
whereas the lower bound on \(d^\perp\) is exactly half that for
the first. In both cases, the product of the two lower bounds
is asymptotic to \(2n\).
More generally, for each of the odd-length families reviewed
above for which both bounds are available, the product of the
two stated lower bounds is at most \((2+o(1))n\).

These results raise the question of how large \(d\) and
\(d^\perp\) can be simultaneously for binary cyclic codes of
rate close to \(1/2\). A large product \(d\cdot d^\perp\)
alone does not guarantee that the two distances are comparable.
Binary self-dual cyclic codes are
of particular interest in this context, as they have rate exactly
\(1/2\) and satisfy \(d=d^\perp\). For a self-dual code of length
\(N\), a lower bound of \(cN\) on \(d\cdot d^\perp=d^2\)
guarantees that both distances are at least \(\sqrt{cN}\).

Consider binary self-dual cyclic codes of length \(N=2(2^m-1)\).
For odd \(m\ge3\), Heijne and Top~\cite{HeijneTop} constructed
an infinite family of such codes with minimum distance
\(d\ge\lceil\sqrt{N}\rceil\).
Chen and Ding~\cite{ChenDing} subsequently obtained the same
lower bound by combining the Plotkin construction with the
generalized van Lint theorem, using binary dual-containing
cyclic codes as building blocks.

Building on the approach of Chen and Ding~\cite{ChenDing},
Wang et al.~\cite{WangEtAl} proposed four constructions of binary
self-dual cyclic codes with minimum-distance lower bounds
exceeding the square-root bound.
In particular, for even \(m\ge6\), their first construction yields
\[
d\ge 2^{m/2+1}-2=\sqrt{2N+4}-2.
\]
For even \(m\ge8\), Heng and Du~\cite{Heng} determined the exact
minimum distance of a subfamily of codes obtained from the second
construction of Wang et al.~\cite{WangEtAl}, showing that
\(d=2^{m/2+1}-2\).
For odd \(m\ge7\), He~\cite{HeRoos} derived an improved lower bound
\[
d\ge \frac{3}{2}\sqrt{N+2}-2
\]
by applying the Roos bound to the duals of primitive binary BCH
codes.

Among these constructions, the strongest lower bounds on
\(d^2\) are asymptotic to \(2N\) and \(9N/4\) for even and odd
\(m\), respectively. In particular, the codes in~\cite{HeRoos}
satisfy \(d\cdot d^\perp>2N\) for all sufficiently large odd
\(m\). It is therefore natural to ask whether the leading constant
\(9/4\) in the lower bound on \(d^2\) can be improved at these
lengths. A more fundamental question is whether there exists
an infinite family of binary self-dual cyclic codes whose minimum
distance grows faster than any fixed multiple of \(\sqrt{N}\),
i.e., \(d/\sqrt{N}\to\infty\) as \(N\to\infty\).

\subsection{Our Results}

In this paper, we address both questions raised above by presenting
three new constructions of binary self-dual cyclic codes with
parameters \([N,N/2,d]\). Our main results are summarized below.

\begin{itemize}
\item For every odd integer \(m\ge9\), our first construction
(Theorem~\ref{thm:first}) yields a binary self-dual cyclic code
of length \(N=2(2^m-1)\) with
\[
d\ge
\begin{cases}
2\sqrt{N+2}-10,
& \text{if }m\equiv1\pmod{4},\\
2\sqrt{N+2}-\max\{10,(N+2)^{1/4}\},
& \text{if }m\equiv3\pmod{4}.
\end{cases}
\]
In particular, \(d\ge 2\sqrt{N}-N^{1/4}\) for all sufficiently
large odd \(m\). This improves upon the lower bounds
in~\cite{HeijneTop,ChenDing,WangEtAl,HeRoos} at the same lengths,
increasing the leading constant in the minimum-distance lower
bound from \(3/2\) to \(2\).

\item Let \(m=3^r\) with \(r\ge2\), and let \(\ell=3^s\) with
\(s\ge0\). Our second construction (Theorem~\ref{thm:second})
yields a binary self-dual cyclic code of length \(N=2\ell(2^m-1)\)
with
\[
 d\ge\min\left\{\frac{5\ell}{18}2^{(m-1)/2},\,2^{m-1}+1\right\}.
\]
For \(\ell\in\{m,3m\}\), this bound implies
\(d\ge\frac{5}{36\sqrt2}\sqrt{N\log_2 N}\).
If \(\ell\) is the smallest power of three greater than or equal to
\((3/2)2^{(m-1)/2}\), then
\[
 d>\frac18 N^{2/3}.
\]

\item For every odd integer \(m\ge3\), our third construction
(Theorem~\ref{thirdcons}) yields a binary self-dual cyclic code
of length \(N=2(2^m-1)\) with
\[
 d>\frac{N}{8\cdot2^{\varphi(m)}}
   >\frac18 N^{1-\varphi(m)/m},
\]
where \(\varphi\) is Euler's totient function.
Since \(\varphi(m)/m=\prod_{p\mid m}(1-1/p)\), the exponent
depends only on the distinct prime divisors of \(m\).
For example, if \(105\mid m\), then
\(\varphi(m)/m\le16/35\) and hence
\[
 d>\frac18 N^{19/35}.
\]
Thus \(d/\sqrt N\to\infty\) as \(m\) runs through the odd
multiples of \(105\). More generally, for every fixed
\(\epsilon>0\), there exists an odd integer \(M\) such that
\[
 d\ge N^{1-\epsilon}
 \quad\text{for all sufficiently large }m\equiv M\pmod{2M}.
\]
In particular, the set of such odd exponents has positive lower
density. Taking \(m\) to be the product of the first \(j\) odd
primes also yields a single infinite family with \(d=N^{1-o(1)}\)
as \(j\to\infty\).
\end{itemize}

For every odd \(m\ge9\), the first and third constructions
produce codes of the same length. The lower bound on \(d\)
in Theorem~\ref{thm:first} is asymptotic to \(2\sqrt N\) as
\(m\to\infty\) through the odd integers. When \(m\) is prime,
\(\varphi(m)=m-1\). In this case, the bound in Theorem~\ref{thirdcons}
reduces to \(d\ge2\) after rounding up to the next even integer.
For every odd multiple \(m\) of \(105\), however, the code from
the third construction has strictly larger minimum distance than
the code from the first, as we show in Section~\ref{sec:third}.

The second and third constructions use a common decomposition
of cyclic codes. By pairing the components corresponding to a root
of unity and its inverse, we can control the minimum distance and
the dual distance simultaneously. For the second construction,
we apply this decomposition to successive powers of three.
For the third construction, we apply it recursively to the factors
of \(2^m-1\). At each step we choose a factor according to the
multiplicative order of \(2\) modulo that factor. We prove that,
along any path of the recursion, the product of the factors
used in steps that extend the field is less than \(2^{\varphi(m)+1}\).

Since the minimum distance and the dual distance of a self-dual
code coincide, all three constructions also provide lower bounds
on \(d\cdot d^\perp\) for binary cyclic codes of rate exactly \(1/2\).
For the first construction, the lower bound on \(d\cdot d^\perp\)
is asymptotic to \(4N\), compared with \(9N/4\)
in~\cite{HeRoos} at the same lengths.
For the second and third constructions, we obtain infinite families with
\(d\cdot d^\perp>N^{4/3}/64\) and
\(d\cdot d^\perp=N^{2-o(1)}\), respectively.

The third construction also produces an infinite family of binary
cyclic codes of odd length \(n=2^m-1\) and dimension \((n+1)/2\)
with \(d\cdot d^\perp=n^{2-o(1)}\) (Remark~\ref{rem:odd-product}).
Thus \(d\cdot d^\perp/n\to\infty\), resolving the open problem
posed by Zheng, Fang, and Qiu~\cite[Sec.~VI]{ZhengFangQiu}.

\subsection{Organization}
In Section~\ref{sec:preliminaries}, we recall some basic definitions
and results. In Section~\ref{sec:first}, we present the first
construction using a dual-containing BCH code.
In Section~\ref{sec:second}, we establish a decomposition of cyclic
codes and apply it to the second construction.
In Section~\ref{sec:third}, we construct the defining set recursively
and derive a lower bound on the minimum distance in terms of
\(\varphi(m)\). Section~\ref{sec:conclusion} concludes the paper
and poses an open problem.

\Needspace{8\baselineskip}
\section{Preliminaries}\label{sec:preliminaries}
For $n>1$ and $\gcd(n,i)=1$, let $\ord_n(i)$ denote the smallest
positive integer $l$ such that $i^l\equiv 1\pmod n$.
We write $[a,b]$ for the integer interval $\{a,a+1,\ldots,b\}$.
\subsection{Cyclotomic Cosets}
Let $n>1$ be odd, and let \(\mathbb{Z}_n=\{0,1,\ldots,n-1\}\) be the ring of integers
modulo \(n\). For any \(i\in\mathbb{Z}_n\), the \(2\)-cyclotomic
coset \(C_i^{(2,n)}\) of \(i\) modulo \(n\) is defined as
\[
C_i^{(2,n)}
=
\left\{
i2^j\bmod n \mid 0\leq j\leq l_i-1
\right\},
\]
where \(l_i\) is the smallest positive integer \(l\) such that
\(i2^l\equiv i\pmod n\). Hence
\(\lvert C_i^{(2,n)}\rvert=l_i\). The smallest element of
\(C_i^{(2,n)}\) is called its \emph{coset leader}. Let
\(\Gamma_{(2,n)}\) be the set of all coset leaders. Then
\[
\mathbb{Z}_n
=
\bigcup_{i\in\Gamma_{(2,n)}}C_i^{(2,n)},
\]
and for distinct \(a,b\in\Gamma_{(2,n)}\),
\[
C_a^{(2,n)}\cap C_b^{(2,n)}=\emptyset.
\]

Let \(m=\operatorname{ord}_n(2)\), and let \(\beta\) be a primitive
\(n\)th root of unity in \(\mathbb{F}_{2^m}\).
Grouping the roots of \(x^n-1\) into Frobenius orbits, we obtain
\[
x^n-1
=
\prod_{i\in\mathbb{Z}_n}(x-\beta^i)
=
\prod_{i\in\Gamma_{(2,n)}}m_{\beta^i}(x),
\]
where
\[
m_{\beta^i}(x)
=
\prod_{j\in C_i^{(2,n)}}(x-\beta^j)
\in\mathbb{F}_2[x].
\]
Thus \(m_{\beta^i}(x)\) is the minimal polynomial of \(\beta^i\)
over \(\mathbb{F}_2\).

Let \(\mathcal{C}\) be a binary cyclic code of length \(n\) with generator
polynomial \(g(x)\). Then there exists a subset
\(T\subseteq\Gamma_{(2,n)}\) such that
\[
g(x)=\prod_{i\in T}m_{\beta^i}(x).
\]
The \emph{defining set} of \(\mathcal{C}\) with respect to
\(\beta\) is $T(\mathcal{C})=\bigcup_{i\in T}C_i^{(2,n)}$.
Thus \(\dim(\mathcal{C})=n-\lvert T(\mathcal{C})\rvert\).
The generator polynomial of \(\mathcal{C}^\perp\) shows that
its defining set is
$
-\bigl(\mathbb{Z}_n\setminus T(\mathcal{C})\bigr)
=
\{-i:i\in\mathbb{Z}_n\setminus T(\mathcal{C})\}.
$ Moreover, $\mathcal{C}$ is dual-containing, i.e., $\mathcal{C}^\perp\subseteq \mathcal{C}$, if and only if $T(\mathcal{C})\cap(-T(\mathcal{C}))=\varnothing$. $\mathcal{C}$ is self-orthogonal, i.e., $\mathcal{C}\subseteq \mathcal{C}^\perp$, if and only if $T(\mathcal{C})\cup(-T(\mathcal{C}))=\Z_n$.

We will use the following form of the BCH bound.

\begin{lemma}[{\cite{HuffmanPless}}]\label{lem:bch}
Let \(\mathcal{C}\) be a binary cyclic code of length \(n\)
with defining set \(T(\mathcal{C})\). If \(T(\mathcal{C})\) contains
the \(\delta-1\) consecutive integers \(h,h+1,\ldots,h+\delta-2\)
modulo \(n\) for some integers \(h\) and \(\delta\) with
\(2\leq\delta\leq n\), then \(d(\mathcal{C})\ge\delta\).
\end{lemma}

\subsection{The \texorpdfstring{$(\mathbf{u}\mid \mathbf{u}+\mathbf{v})$}{(u|u+v)} Construction and the Generalized van Lint Theorem}
Let \(\mathcal{C}_1\) and \(\mathcal{C}_2\) be two linear codes over \(\F_{2^s}\) with parameters \([n,k_1,d_1]_{2^s}\) and \([n,k_2,d_2]_{2^s}\), respectively. Their Plotkin sum is defined by
\[\operatorname{Plotkin}(\mathcal{C}_1,\mathcal{C}_2):=\{(\mathbf{u}\mid \mathbf{u}+\mathbf{v}):\mathbf{u}\in \mathcal{C}_1,\ \mathbf{v}\in \mathcal{C}_2\},\]
where \(\mid\) denotes concatenation.
The Plotkin sum has parameters
$[2n,k_1+k_2,\min\{2d_1,d_2\}]_{2^s}$~\cite{MacWilliamsSloane}.
This construction, introduced by Plotkin~\cite{Plotkin} in 1960,
is also known as the \((\mathbf{u}\mid\mathbf{u}+\mathbf{v})\)
construction. The next lemma identifies a cyclic code that is
permutation-equivalent to the Plotkin sum.

\begin{lemma}[{\cite[Theorem~1]{ChenDing}}, The generalized van Lint theorem]\label{lem:vanlint}
Let \(q\) be a power of \(2\), and let \(n\) be an odd positive integer. Let \(\mathcal{C}_1\subseteq\F_q^n\) be a cyclic code with generator polynomial \(g_1(x)\in\F_q[x]\), and let \(\mathcal{C}_2\subseteq\F_q^n\) be the cyclic code generated by \(g_1(x)g_2(x)\), where \(g_2(x)\mid x^n+1\). Then \(\operatorname{Plotkin}(\mathcal{C}_1,\mathcal{C}_2)\) is permutation-equivalent to the repeated-root cyclic code of length \(2n\) generated by
\(g_1(x)^2g_2(x)\).
\end{lemma}

The Plotkin sum of a dual-containing code and its dual is self-dual.
\begin{lemma}[{\cite[Theorem~2]{ChenDing}}]\label{lem:lift}
Let \(\mathcal{C}\subseteq\F_{2^s}^n\) be a Euclidean dual-containing linear code. Then
\[\mathcal{C}'=\{(\mathbf{u}\mid \mathbf{u}+\mathbf{v}):\mathbf{u}\in \mathcal{C},\ \mathbf{v}\in \mathcal{C}^\perp\}\subseteq\F_{2^s}^{2n}\]
is Euclidean self-dual and has minimum distance
\begin{equation}\label{eq:liftd}d(\mathcal{C}')=\min\{d(\mathcal{C}^\perp),2d(\mathcal{C})\}.\end{equation}
\end{lemma}

In particular, let \(\mathcal{C}\) be a dual-containing cyclic code of odd length \(n\), with generator polynomial \(g(x)\) and check polynomial \(h(x)=(x^n-1)/g(x)\). Let \(g_2(x)=h^*(x)/g(x)\), which is a divisor of \(x^n+1\) because \(\mathcal{C}^\perp\subseteq \mathcal{C}\). Then \(\mathcal{C}'\) is permutation-equivalent to a repeated-root cyclic code of length \(2n\) by Lemma~\ref{lem:vanlint} with \(\mathcal{C}_1=\mathcal{C}\) and \(\mathcal{C}_2=\mathcal{C}^\perp\). The latter code has generator polynomial
\[g(x)^2g_2(x)=g(x)h^*(x).\]

\subsection{Reed--Muller Codes}

We use the definition of Reed--Muller codes in terms of evaluations
of Boolean polynomials.

\begin{definition}
For \(0\leq r\leq m\), the binary Reed--Muller (RM) code
\(\mathcal{R}(r,m)\) of order \(r\) and length \(n=2^m\)
consists of the truth tables of all Boolean functions
\(f(\mathbf{x})\), \(\mathbf{x}=(x_1,\ldots,x_m)\), whose
algebraic normal forms have degree at most \(r\).
\end{definition}

We identify each Boolean function \(f\) in \(m\) variables with
its truth table \(\mathbf{f}\), a binary vector of length \(2^m\).

\begin{lemma}[{\cite[Proposition~1]{CarletGraphIndicators}}]\label{CarletGraphIndicators}
Let \(f\) be a Boolean polynomial in \(m\) variables. If
\(\deg(f)<m\), then
\[
\sum_{\mathbf{x}\in\mathbb{F}_2^m}f(\mathbf{x})=0.
\]
\end{lemma}

\begin{lemma}[{\cite[Theorem~1]{KasamiTokura}}]\label{KasamiTokura}
Let $P_r$ be the set of Boolean polynomials in $m$ variables
over $\F_2$ of degree at most $r$, where $2\le r\le m$,
and let $|f|_m$ denote the Hamming weight of $f$.
If $f\in P_r$ and $0<|f|_m<2^{m-r+1}$, then, for some positive
integer $\mu$, an invertible affine change of variables puts
$f$ in one of the following forms.

\begin{enumerate}
\item[$(1)$] $f=y_1\cdots y_{r-\mu}
(y_{r-\mu+1}\cdots y_r+y_{r+1}\cdots y_{r+\mu})$,
where $m\ge r+\mu$ and $r\ge\mu\ge3$.

\item[$(2)$] $f=y_1\cdots y_{r-2}
(y_{r-1}y_r+y_{r+1}y_{r+2}+\cdots+
y_{r+2\mu-3}y_{r+2\mu-2})$,
where $m-r+2\ge2\mu\ge2$.
\end{enumerate}

In both cases, we have
\[
|f|_m=2^{m-r+1}-2^{m-r+1-\mu}.
\]
\end{lemma}

Here \(y_1,\ldots,y_m\) are affine functions of the form
\[
y_i=\sum_{j=1}^{m}a_{ij}x_j+b_i,
\qquad a_{ij},b_i\in\mathbb F_2,
\]
where the matrix \(A=(a_{ij})_{m\times m}\) is nonsingular over
\(\mathbb F_2\). Hence the linear parts of
\(y_1,\ldots,y_m\) are linearly independent.

For $0\le r<m(q-1)$, the generalized Reed--Muller code
$\mathcal{R}_q(r,m)$ consists of the vectors obtained by evaluating
polynomials of total degree at most $r$ at all $q^m$ points of
$\F_q^m$. Puncturing at the origin produces the code
\(\mathcal{R}_q(r,m)^*\). Its parameters are due to Assmus and
Key~\cite{AssmusKey}.
In the following sums, a binomial coefficient with a negative
lower index is taken to be zero. Throughout, the minimum distance
of the zero code is taken to be $+\infty$.

\begin{lemma}[{\cite[Section~5]{AssmusKey}}]\label{punc}
The code \(\mathcal{R}_q(r,m)^*\) has length \(n=q^m-1\), dimension
\[
k=
\sum_{i=0}^{r}\sum_{j=0}^{m}
(-1)^j
\binom{m}{j}
\binom{i-jq+m-1}{i-jq},
\]
and minimum weight
\[
d=(q-r_0)q^{m-r_1-1}-1,
\]
where \(r=r_1(q-1)+r_0\) and \(0\leq r_0<q-1\).
\end{lemma}
\begin{lemma}[{\cite[Section~5.4]{AssmusKey}}]\label{puncdual}
Let $\operatorname{Short}_0$ denote shortening at the origin.
By the duality of puncturing and shortening,
\[
 \bigl(\mathcal{R}_q(r,m)^*\bigr)^\perp
 =\operatorname{Short}_0\mathcal{R}_q(m(q-1)-1-r,m).
\]
This code has length $n=q^m-1$, dimension
\[
k^\perp
=
n-
\sum_{i=0}^{r}\sum_{j=0}^{m}
(-1)^j
\binom{m}{j}
\binom{i-jq+m-1}{i-jq},
\]
and minimum weight
\[
d^\perp\geq(q-r_0')q^{m-r_1'-1},
\]
where
\[
m(q-1)-1-r=r_1'(q-1)+r_0'
\]
and \(0\leq r_0'<q-1\).
\end{lemma}

\subsection{The Chinese Remainder Theorem}
For pairwise coprime positive integers \(m_1,\ldots,m_t\),
the classical Chinese Remainder Theorem states that
\(\Z/(m_1\cdots m_t)\Z\cong\bigoplus_{i=1}^{t}\Z/m_i\Z\).

The following version applies to quotient rings.

\begin{theorem}[{\cite[Section~7.6]{DummitFoote}}, Chinese Remainder Theorem for quotient rings]\label{crt}
Let \(I_1,\ldots,I_t\) be pairwise comaximal ideals of a commutative ring \(R\)
with identity. Then
$R/\bigl(\bigcap_{i=1}^{t} I_i\bigr)\cong \bigoplus_{i=1}^{t} R/I_i$.

\end{theorem}

For example, let $G(x)=\prod_{i=0}^t f_i(x)$ be a product of
distinct monic irreducible polynomials over $\F_2$. Then
\[
 \F_2[x]/(G(x))\cong\bigoplus_{i=0}^t\F_2[x]/(f_i(x)),
 \qquad [f]\longmapsto([f]_{f_0},\ldots,[f]_{f_t}).
\]
For a root $\alpha_i$ of $f_i$, evaluation at $\alpha_i$ identifies
$\F_2[x]/(f_i)$ with $\F_2(\alpha_i)$.

\section{The First Construction}\label{sec:first}
In this section, we construct binary self-dual cyclic codes of
length $N=2(2^m-1)$ for odd $m=2s+1\ge9$.
Following the approach in~\cite{HeijneTop,ChenDing,WangEtAl},
we first construct a binary dual-containing cyclic code of length
$n=2^m-1$ and minimum distance at least $2^{s+1}-5$.
By the Kasami--Tokura classification in Lemma~\ref{KasamiTokura},
we prove that its dual distance is at least $2^{s+2}$ when $s$
is even and at least $2^{s+2}-2^{(s+1)/2}$ when $s$ is odd.
We then apply the $(\mathbf u\mid\mathbf u+\mathbf v)$ construction
and the generalized van Lint theorem to obtain the desired binary
self-dual cyclic code.

For each integer \(i\) with \(0\le i\le n\), we write its binary
expansion, starting with the least significant bit, as
\[
\bar{i}=(i_0,i_1,\ldots,i_{m-1})_2,
\]
where
$
i=i_0+i_1 2+\cdots+i_{m-2}2^{m-2}+i_{m-1}2^{m-1}
$
and each \(i_j\in\{0,1\}\). Let
$
\wt_2(\bar{i})=\sum_{j=0}^{m-1}i_j
$. Write $C_j:=C_j^{(2,n)}$. Let \(\mathcal{C}\) be the binary cyclic code of length \(n\) with defining set
\begin{equation}\label{eq:T}T(\mathcal{C})=\bigcup_{j=1}^{2^{s+1}-6}C_j,\end{equation}
with respect to a primitive element $\alpha$ of \(\F_{2^m}\).
Let \(g(x)\) be the generator polynomial of \(\mathcal{C}\), and let \(h(x)=(x^n-1)/g(x)\) be its check polynomial.

The following lemma shows that \(\mathcal{C}\) is dual-containing and relates it to a punctured Reed--Muller code.
\begin{lemma}\label{lem:seed} The code $\mathcal C$ in~\eqref{eq:T} is a dual-containing binary cyclic code with \(d(\mathcal{C})\ge {2^{s+1}}-5\). Moreover, the punctured Reed--Muller code \(\mathcal{R}(s,m)^*\) is contained in \(\mathcal{C}\).
\end{lemma}
\begin{proof}
If \(T(\mathcal{C})\cap(-T(\mathcal{C}))\ne\varnothing\), then for some \(1\le u,v\le 2^{s+1}-6\) and \(0\le k<m\), we have \(2^ku+v\equiv0\pmod n\). By exchanging \(u\) and \(v\) and multiplying the congruence by a suitable power of \(2\), we may assume \(0\le k\le s\). Then we have
\[0<2^ku+v\le(2^s+1)(2^{s+1}-6)<2^{2s+1}-1=n,\]
a contradiction. Thus \(\mathcal{C}\) is dual-containing.
Since \(T(\mathcal{C})\) contains the consecutive integers
\(1,\ldots,2^{s+1}-6\), the BCH bound in Lemma~\ref{lem:bch}
implies \(d(\mathcal{C})\ge 2^{s+1}-5\).

We now prove $\mathcal R(s,m)^*\subseteq\mathcal C$.
Fix a basis $\{\beta_0,\ldots,\beta_{m-1}\}$ of $\F_{2^m}$ over
$\F_2$. For $u=\sum_{k=0}^{m-1}x_k\beta_k$, write
$\mathbf x=(x_0,\ldots,x_{m-1})\in\F_2^m$.
Let $f$ be a Boolean polynomial of degree at most $s$ and set
$f(u)=f(\mathbf x)$. Let $\mathbf c_f$ be the vector corresponding
to the polynomial
\[c_f(x)=\sum_{i=0}^{n-1}f(\alpha^i)x^i.\]
It suffices to prove that \(c_f(\alpha^j)=0\) for
\(1\le j\le 2^{s+1}-6\). Fix such a \(j\) and write
\(j=2^{t_1}+\cdots+2^{t_{\wt_2(\bar{j})}}\), where
\(\wt_2(\bar{j})\le s\). Then
\begin{align*}
c_f(\alpha^j)&=\sum_{i=0}^{n-1} f(\alpha^i)(\alpha^j)^i=\sum_{u\in\F_{2^m}^{*}} f(u)u^j=\sum_{\mathbf{x}\in\F_2^m} f(\mathbf{x})
  \left(\sum_{k=0}^{m-1}x_k\beta_k\right)^j\\
&=\sum_{\mathbf{x}\in\F_2^m} f(\mathbf{x})
  \prod_{a=1}^{\wt_2(\bar{j})}\left(\sum_{k=0}^{m-1}x_k\beta_k^{2^{t_a}}\right)=0.
\end{align*}
To justify the last equality, note that the summand has degree at most
$s+\wt_2(\bar{j})\le 2s<m$. Thus each monomial omits
at least one variable. Summing over that variable produces two
equal terms, which cancel in characteristic two. This argument
extends Lemma~\ref{CarletGraphIndicators} to polynomials with
coefficients in $\F_{2^m}$ evaluated on $\F_2^m$. Since \(c_f(x)\) has coefficients in \(\F_2\), it follows
that \(c_f(\alpha^i)=0\) for every \(i\in C_j\) and hence for
every \(i\in T(\mathcal{C})\). Thus \(\mathbf{c}_f\in\mathcal{C}\).

Moreover, we have
\[\mathcal{C}^\perp\subseteq(\mathcal{R}(s,m)^*)^\perp
=\operatorname{Short}_0\mathcal{R}(s,m),\]
where the equality follows from Lemma~\ref{puncdual} since $m-1-s=s$.
Thus adjoining a zero at $u=0$ embeds $\mathcal C^\perp$ in
$\mathcal R(s,m)$ without changing Hamming weights.
\end{proof}

The next lemma identifies the zeros of \(\mathcal{C}^\perp\) needed below.
\begin{lemma}\label{lem:zeros}
We have \([0,2^{s+1}-2]\cup[2\cdot2^{s+1},3\cdot2^{s+1}-2]\subseteq T(\mathcal{C}^\perp)\). Moreover, if \(0\le e<2^{s+2}-1\) and \(e\equiv3\pmod4\), then either \(e\in T(\mathcal{C}^\perp)\) or \(e=2^{s+1}-1\).
\end{lemma}
\begin{proof}
Note that \(0\notin T(\mathcal{C})\), so \(0\in T(\mathcal{C}^\perp)\). Let \(1\le e\le 2^{s+1}-2\). Every \(j\in T(\mathcal{C})\) satisfies \(\wt_2(\bar{j})\le s\), and hence \(\wt_2(\overline{n-j})\ge s+1\). Since \(\wt_2(\bar{e})\le s\), we have \(e\notin-T(\mathcal{C})\). Thus \(e\in T(\mathcal{C}^\perp)\).
For \(e\in[2\cdot2^{s+1},3\cdot2^{s+1}-2]\), it remains to consider \(\wt_2(\bar{e})=s+1\). Then \(e=3\cdot2^{s+1}-1-2^h\), and its binary expansion is \[\left(\underbrace{1,\cdots,1}_{h},0,
\underbrace{1,\cdots,1}_{s-h},0,1,
\underbrace{0,\cdots,0}_{s-2}\right),\] where \(0\le h\le s\).

The binary expansion of \(n-e\) is
\[\left(\underbrace{0,\cdots,0}_{h},1,
\underbrace{0,\cdots,0}_{s-h},1,0,
\underbrace{1,\cdots,1}_{s-2}\right).\]
Let \(\operatorname{CL}(a)\) denote the coset leader of \(C_a\).
Multiplication by \(2\) modulo \(n\) cyclically shifts the binary
digits. For \(1\le h\le s-1\), no cyclic shift has \(s\) consecutive
zeros in the most significant positions, so
\(\operatorname{CL}(n-e)\ge 2^{s+1}\).
For \(h=0\) and \(h=s\), the smallest cyclic shift places the
run of \(s\) zeros in the \(s\) most significant positions.
The corresponding coset leaders are \(2^{s+1}-3\) and
\(2^{s+1}-5\), respectively. Thus
\(\operatorname{CL}(n-e)\ge 2^{s+1}-5>2^{s+1}-6\).
Therefore \(n-e\notin T(\mathcal{C})\), and hence \(e\in T(\mathcal{C}^\perp)\).
Finally, let \(0\le e<2^{s+2}-1\) and \(e\equiv3\pmod4\). The case \(\wt_2(\bar e)\le s\) follows as above. If \(\wt_2(\bar{e})=s+1\), then
\[e=2^{s+2}-1-2^j,\qquad 2\le j\le s+1.\]
The possible exception is \(e=2^{s+1}-1\) when \(j=s+1\). For \(2\le j\le s\), the two runs of zeros in the cyclic expansion
of \(n-e\) have lengths \(j\) and \(s+1-j\). If \(j<s\), both
lengths are less than \(s\), so \(\operatorname{CL}(n-e)\ge2^{s+1}\).
If \(j=s\), moving the run of \(s\) zeros to the most significant
positions gives \(\operatorname{CL}(n-e)=2^{s+1}-3\).
In both cases the coset leader exceeds \(2^{s+1}-6\). This completes the proof.
\end{proof}

Index the coordinates of \(\mathcal{C}^\perp\) by \(1,\alpha,\ldots,\alpha^{n-1}\). For \(\mathbf{c}\in \mathcal{C}^\perp\), let \(S\subseteq\F_{2^m}^{*}\) be the set of field elements corresponding to its support, and put \(p_j=\sum_{z\in S}z^j\). Then \(p_j=c(\alpha^j)\), and \(p_j=0\) whenever \(j\in T(\mathcal{C}^\perp)\).
We use these zeros to prove the following property of the support of a low-weight codeword of \(\mathcal{C}^\perp\).
\begin{lemma}\label{lem:shift}
Let \(\mathbf{0}\ne \mathbf{c}\in \mathcal{C}^\perp\) have \(\wt(\mathbf{c})<2^{s+2}\). Then there is no \(a\in\F_{2^m}^*\) such that \(S+a=S\).
\end{lemma}
\begin{proof}
Suppose that \(S+a=S\) for some \(a\in\F_{2^m}^*\).
Let \(J=3\cdot 2^{s+1}-1\) and put $A=2^{s+1}$.
Since \(A\) is a power of \(2\), we have in \(\F_{2^m}[x]\)
\[(x+a)^J=(x^{2A}+a^{2A})\sum_{i=0}^{A-1}x^i a^{A-1-i}.\]
The assumption \(S+a=S\) implies
\begin{align*}
p_J
&=\sum_{z\in S}(z+a)^J =\sum_{z\in S}(z^{2A}+a^{2A})
  \sum_{i=0}^{A-1}z^i a^{A-1-i}\\
&=\sum_{i=0}^{A-1}a^{A-1-i}
  \bigl(p_{2A+i}+a^{2A}p_i\bigr)=p_J+a^{2A}p_{A-1},
\end{align*}
where the last equality follows from Lemma~\ref{lem:zeros}.
Canceling \(p_J\) on both sides and using \(a\ne0\), we obtain
\(p_{2^{s+1}-1}=0\). Combining this identity with the last
assertion of Lemma~\ref{lem:zeros}, we conclude that
\begin{equation}\label{eq:allpe}
p_e=0\qquad(0\le e<2^{s+2}-1,\ e\equiv3\pmod4).
\end{equation}

Let \(w=|S|\) and \(F(x)=\prod_{z\in S}(x-z)\). We have \(4\mid w\) because \(\mathcal{C}^\perp\subseteq\operatorname{Short}_0\mathcal{R}(s,m)\) and the weights in \(\mathcal{R}(s,m)\) are divisible by \(4\) when $s\ge 4$ \cite{MacWilliamsSloane}. The map \(z\mapsto z+a\) partitions \(S\) into pairs because \(S+a=S\). Thus \(F(x)=Q_0(x^2+ax)\) for some polynomial \(Q_0\), and
$F'(x)=aQ_0'(x^2+ax)\ne0$ because \(F\) has distinct roots.
In characteristic two, every nonzero term of \(Q_0'\) has even
degree. Hence
\[D:=\deg(F')=2\deg Q_0'\equiv0\pmod4.\]
Let \(b\ne0\) be the leading coefficient of \(F'\), and let \(e=w-D-1\). Since \(D\le w-1\) and both \(w\) and \(D\) are divisible by \(4\), we have \(0\le e\le w-1<2^{s+2}-1\) and \(e\equiv3\pmod4\). Thus \(p_e=0\) by~\eqref{eq:allpe}.

On the other hand, consider
\[H(x)=\sum_{z\in S}z^e\prod_{\substack{u\in S\\u\ne z}}(x-u).\]
Its degree is at most \(w-1\), and \(H(z)=z^eF'(z)\) for every \(z\in S\). Since \(\deg(x^eF')=e+D=w-1\), the polynomial \(H(x)-x^eF'(x)\) has degree at most \(w-1\) and has \(w\) distinct roots. Thus \(H(x)=x^eF'(x)\). Comparing the coefficients of \(x^{w-1}\) in
\[x^eF'(x)=\sum_{z\in S}z^e\prod_{\substack{u\in S\\u\ne z}}(x-u),\]
we obtain \(p_e=\sum_{z\in S}z^e=b\ne0\), which is a contradiction.
\end{proof}

We now obtain the first family of binary self-dual cyclic codes.
\begin{theorem}\label{thm:first}
Let $m=2s+1\ge9$ and $N=2(2^m-1)$. For the code $\mathcal C$
in~\eqref{eq:T}, let $g(x)$ and $h(x)$ be its generator and check
polynomials, respectively. The cyclic code $\mathcal C'$ of length
$N$ generated by $g(x)h^*(x)$ is binary self-dual and satisfies
\[
d(\mathcal{C}')\ge
\begin{cases}
  2^{s+2}-10, & \text{if }\  s\  \text{is even}, \\
  2^{s+2}-\max\{10,2^{(s+1)/2}\},  & \text{otherwise}.
\end{cases}
\]
\end{theorem}
\begin{proof}
By Lemmas~\ref{lem:vanlint}, \ref{lem:lift}, and~\ref{lem:seed},
\(\mathcal{C}'\) is a binary self-dual cyclic code of length $N$.
Its minimum distance is \(d(\mathcal{C}')=\min\{2d(\mathcal{C}),d(\mathcal{C}^\perp)\}\).
Since \(d(\mathcal{C})\ge 2^{s+1}-5\), it remains to bound
\(d(\mathcal{C}^\perp)\) from below.

Let \(\mathbf{0}\ne \mathbf{c}=(c_0,c_1,\ldots,c_{n-1})\in \mathcal{C}^\perp\).
By the proof of Lemma~\ref{lem:seed},
$\mathbf{c}'=(0,c_0,c_1,\ldots,c_{n-1})\in \mathcal{R}(s,m)$.
Assume that \(\wt(\mathbf{c}')<2^{s+2}\). By Lemma~\ref{KasamiTokura},
after an invertible affine change of variables, the Boolean function
$f$ corresponding to $\mathbf{c}'$ has one of the following two forms.
\begin{enumerate}
\item[$(1)$]

$f=y_1\cdots y_{s-\mu}
\left(
y_{s-\mu+1}\cdots y_s
+
y_{s+1}\cdots y_{s+\mu}
\right)$, where
$m\ge s+\mu,
\qquad
s\ge\mu\ge3,
$ or

\item[$(2)$]
$f=y_1\cdots y_{s-2}
\bigl(y_{s-1}y_s+y_{s+1}y_{s+2}
+\cdots +y_{s+2\mu-3}y_{s+2\mu-2}
\bigr),
$
where
$m-s+2\ge2\mu\ge2$.
\end{enumerate}
An invertible affine change of variables preserves the existence
of a nonzero translation that leaves the support invariant.
We distinguish two cases according to the parity of $s$.

Case I. Suppose that $s$ is even. In Form $(1)$, the common kernel
of the linear parts of $y_1,\ldots,y_{s+\mu}$ has dimension
$s-\mu+1>0$ since $\mu\le s$. In Form $(2)$, the corresponding
kernel for $y_1,\ldots,y_{s+2\mu-2}$ has dimension $s-2\mu+3>0$
since $s$ is even and $2\mu\le s+3$. In either case, translation
by any nonzero vector in the common kernel leaves all the affine
functions appearing in $f$ unchanged. Thus $S+a=S$ for some
nonzero $a$, contradicting Lemma~\ref{lem:shift}.

Case II. Suppose that $s$ is odd. The same argument excludes
Form $(1)$ and also Form $(2)$ when $2\mu<s+3$. The only
remaining possibility is Form $(2)$ with $2\mu=s+3$, in which
case $\wt(\mathbf{c}')=2^{s+2}-2^{(s+1)/2}$ by Lemma~\ref{KasamiTokura}.

It follows that
\[
d(\mathcal{C}^{\perp})\ge
\begin{cases}
  2^{s+2}, & \text{if }\  s\  \text{is even}, \\
  2^{s+2}-2^{(s+1)/2},  & \text{otherwise}.
\end{cases}
\]
The result now follows from
$d(\mathcal{C}')= \min\{2d(\mathcal{C}),d(\mathcal{C}^{\perp})\}$.
\end{proof}

\begin{remark}
At the same lengths, He~\cite[Theorem~1]{HeRoos} obtained
$d\ge(3\cdot 2^{(m+1)/2})/2-2$ for odd $m\ge7$. The lower bound in
Theorem~\ref{thm:first} is strictly larger for every odd $m\ge9$,
since $\max\{10,\sqrt {2^{(m+1)/2}}\}<2^{(m+1)/2}/2+2$ for $2^{(m+1)/2}\ge32$.
Table~\ref{tab:first-comparison} summarizes the comparisons.
\end{remark}
\begin{table*}[!ht]
\centering
\caption{Binary self-dual cyclic codes with minimum distance \(d\) and dual distance \(d^{\perp}\)}
\label{tab:first-comparison}
\small
\setlength{\tabcolsep}{4pt}
\renewcommand{\arraystretch}{1.25}

\begin{tabular}{|>{\centering\arraybackslash}p{6.5cm}|>{\centering\arraybackslash}p{6.5cm}|c|c|}
\hline
\(m\) & \(d\) (lower bound unless marked \(=\)) & \(d\cdot d^{\perp}
\) & Reference \\ \hline

\(m \ge 3\) is odd & \(2^{(m+1)/2}\) & $ \gtrsim N$ & \cite{ChenDing} \\ \hline

\(2^m-1\) is prime, \(2^m-1\equiv 7 \pmod 8\)
& \( \lceil \sqrt{2^m-1} \rceil \) & $ \gtrsim\frac{1}{2}N$ & \cite{ChenDing} \\ \hline

\(m \ge 7\) is odd & \((3\cdot 2^{(m+1)/2})/2-2\) & $ \gtrsim \frac{9}{4}N$ & \cite{HeRoos} \\ \hline

\(m \ge 8\) is even (subfamily in~\cite[Th.~1]{Heng})
& \(=2^{m/2+1}-2\) & $ \sim 2N$ & \cite{Heng} \\ \hline

\(m \ge 3\) is odd & \(2^{(m+1)/2}\) & $ \gtrsim N$ & \cite{HeijneTop} \\ \hline

\(m\ge 11\) is odd
& $2^{(m+1)/2}+2$ & \( \gtrsim N\) & \cite{WangEtAl} \\ \hline

\(m\ge 5\) is odd
& \(\min\{2\delta,2^{(m+1)/2}+t+[t \ \text{odd}]\}\) & \(\gtrsim N\)
&  \cite{WangEtAl} \\ \hline

\(m\ge 6\) is even
& \(2^{(m/2)+1}-2\) & \( \gtrsim2N\) & \cite{WangEtAl} \\ \hline

\(m\ge 6\) is even
& \(2^{(m/2)}+2^{(m/2)-1}\) & $\gtrsim \frac{9}{8}N$ & \cite{WangEtAl} \\ \hline
\(m\ge 9\) is odd
& \(2^{(m+3)/2}-10\) for even $s$, \newline \(2^{(m+3)/2}-\max\{10,2^{(m+1)/4}\}\) for odd $s$ & $\gtrsim 4N$ & Theorem~\ref{thm:first}\\ \hline
\end{tabular}
\medskip
\parbox{\linewidth}{\footnotesize Here $s=(m-1)/2$ in the last row. In \cite{WangEtAl}, $2^{(m+1)/2}-4t-5<\delta\le 2^{(m+1)/2}-4t-1$ for $0\le t\le 2^{(m-5)/2}-1$ when $m\ge 5$ is odd.}
\end{table*}
\begin{example}
Let \(s=4\), $m=2s+1=9$, and $N=2(2^m-1)=1022$. Then the binary self-dual cyclic code in Theorem~\ref{thm:first} has parameters $[1022,511,\ge 54]$.  At this length, the bounds in~\cite[Example~41]{WangEtAl} and~\cite[Theorem~1]{HeRoos} are $36$ and $46$, respectively.
\end{example}
\begin{example}
Let \(s=5\), $m=2s+1=11$, and $N=2(2^m-1)=4094$. Then the binary self-dual cyclic code in Theorem~\ref{thm:first} has parameters $[4094,2047,\ge 118]$. At this length, Chen and Ding~\cite[Eq.~(5)]{ChenDing} obtained $d\ge64$, and He~\cite[Theorem~1]{HeRoos} obtained $d\ge94$.
\end{example}

\section{The Second Construction}\label{sec:second}

In this section, we construct binary self-dual cyclic codes of length
\(N=2\ell(2^m-1)\), where both \(m\) and \(\ell\) are powers of three.
We first show how to combine shorter cyclic codes over extension
fields into a cyclic code over the base field. We then apply the
\((\mathbf u\mid\mathbf u+\mathbf v)\) construction to punctured
generalized Reed--Muller codes to obtain the required self-dual
cyclic codes over the extension fields. A suitable choice of
\(\ell\) yields an infinite family with \(d>N^{2/3}/8\).

\subsection{A Construction of Cyclic Codes over the Base Field}

Let \(q\) be a power of two. To lift a linear code over \(\F_q\)
to an extension field, take a generator matrix of the code and
form its row space over the extension field. Lifting preserves
dimension and commutes with taking duals. It also preserves
minimum distance~\cite[Theorems~4 and~5]{Dinglifted}.
Indeed, expand any nonzero word of the lifted code in a basis
of the extension over \(\F_q\). Each coefficient vector
belongs to the original code, and at least one is nonzero.
The support of any such vector is contained in that of the
lifted word. Conversely, the original
code is contained in its lift. The lift of a cyclic code is cyclic
because cyclic shifts commute with linear combinations.

Let \(n_0\) and \(n_1\) be relatively prime positive integers with
\(n_1\) odd, and let \(r>1\) divide \(n_1\). By the Chinese
Remainder Theorem, we can index the coordinates of a vector \(\mathbf c\) of length
\(n_0n_1\) by \((u,v)\in\Z_{n_0}\times\Z_{n_1}\), where
\(c_{u,v}=c_i\) if \(i\equiv u\pmod{n_0}\) and
\(i\equiv v\pmod{n_1}\).
Let \(\beta\) be a primitive \(n_1\)th root of unity.
For \(j\in\Z_{n_1}\), define
\[
 w_u(j)=\sum_{v=0}^{n_1-1}c_{u,v}\beta^{jv},
 \qquad
 \mathbf w(j)=(w_0(j),\ldots,w_{n_0-1}(j)).
\]
To treat all the indices divisible by \(r\) together, put
\[
 b_{u,z}=\sum_{\substack{v\in\Z_{n_1}\\v\equiv z\pmod{n_1/r}}}c_{u,v},
 \qquad z\in\Z_{n_1/r}.
\]
We regard \(\mathbf b=(b_{u,z})\) as a vector of length \(n_0n_1/r\)
using the same coordinate correspondence modulo \(n_0\) and \(n_1/r\).

The remaining indices form the set \(I=\{j\in\Z_{n_1}:r\nmid j\}\).
For \(j\in I\), let
\[
 h_j=\min\{h\ge1:q^h j\equiv j\ \text{or}\ -j\pmod{n_1}\}.
\]
Take one representative from each orbit in \(I\) under multiplication
by \(q\) and \(-1\), and denote the set of representatives by \(J\).
For each \(j\in J\), the corresponding orbit consists of the
\(2h_j\) distinct residues \(\pm q^t j\), \(0\le t<h_j\).
Indeed, a repetition with different exponents would contradict the
minimality of \(h_j\), and \(j\not\equiv-j\pmod{n_1}\) since \(n_1\)
is odd and \(j\ne0\).

\begin{lemma}\label{lem:combine}
Let \(\mathcal C_0\) be a cyclic code of length \(n_0n_1/r\)
over \(\F_q\). For each \(j\in J\), let \(\mathcal C_j\)
be a cyclic code of length \(n_0\) over \(\F_{q^{h_j}}\).
Lift all these codes to a common finite extension \(K\) containing
\(\beta\), and denote the lifts by \(\widetilde{\mathcal C}_j\).
For a code \(\mathcal D\) over \(K\), let \(\mathcal D^{[q^t]}\)
denote the code obtained by raising each coordinate to the
\(q^t\)th power. Then the code
\begin{equation}\label{eq:combine}
 \mathcal C=\left\{\mathbf c\in\F_q^{n_0n_1}:
 \begin{array}{l}
 \mathbf b\in\widetilde{\mathcal C}_0,\\
 \mathbf w(\pm q^t j)\in\widetilde{\mathcal C}_j^{[q^t]}
 \quad(j\in J,\ 0\le t<h_j)
 \end{array}\right\}
\end{equation}
is cyclic and has dimension
\[
 \dim\mathcal C=\dim\mathcal C_0+
            \sum_{j\in J}2h_j\dim\mathcal C_j,
\]
where the dimensions on the right are taken over the respective
fields. Moreover,
\[
\begin{aligned}
 d(\mathcal C)&\ge\min\left\{r d(\mathcal C_0),\
                     \min_{j\in J}d(\mathcal C_j)\right\},\\
 d(\mathcal C^\perp)&\ge\min\left\{r d(\mathcal C_0^\perp),\
                     \min_{j\in J}d(\mathcal C_j^\perp)\right\}.
\end{aligned}
\]
Replacing each constituent in~\eqref{eq:combine} by its dual gives
\(\mathcal C^\perp\). In particular, if all the constituents are
self-dual (respectively, dual-containing), then so is \(\mathcal C\).
\end{lemma}

\begin{proof}
First allow the coordinates of \(\mathbf c\) in~\eqref{eq:combine}
to range over \(K\). For \(0\le i<n_1/r\), we have
\[
 w_u(ri)=\sum_{z=0}^{n_1/r-1}b_{u,z}(\beta^r)^{iz}.
\]
Since \(\beta^r\) has order \(n_1/r\), the vectors
\(\mathbf w(ri)\) determine \(\mathbf b\) uniquely and conversely.
The Fourier transform in the second coordinate is invertible, with
\[
 c_{u,v}=\sum_{j=0}^{n_1-1}w_u(j)\beta^{-jv},
\]
since \(n_1\) is odd and \(K\) has characteristic two.
Thus the map from \(\mathbf c\) to
\(\mathbf b\) and the vectors \(\mathbf w(j)\), \(j\in I\),
is a \(K\)-linear isomorphism of the ambient spaces. The dimension
formula follows over \(K\), since the constraints on these vectors
are independent.

A cyclic shift of \(\mathbf c\) shifts \(\mathbf b\) cyclically
and replaces \(w_u(j)\) by \(\beta^j w_{u-1}(j)\), with subscripts
taken modulo \(n_0\). All the constituent codes and their conjugates
are linear and cyclic. Hence the code over \(K\) is cyclic.

We next show that this code is defined over \(\F_q\).
Raising \(\mathbf c\) coordinatewise to the \(q\)th power
replaces \(\mathbf b\) by \(\mathbf b^{[q]}\) and sends the
component \(\mathbf w(j)\) to \(\mathbf w(j)^{[q]}\) at index
\(qj\). The lift of \(\mathcal C_0\) is invariant under this map.
For \(j\in J\), after \(h_j\) steps the index is \(j\) or \(-j\)
and
\(\widetilde{\mathcal C}_j^{[q^{h_j}]}=\widetilde{\mathcal C}_j\).
The same constituent is prescribed at opposite indices, so the
code over \(K\) is invariant under coordinatewise \(q\)th powering.
This map preserves reduced row echelon form. By uniqueness, it
fixes the generator matrix in reduced row echelon form, so all
entries lie in \(\F_q\). For any codeword over \(\F_q\), the
coefficients in this row basis are its entries in the pivot columns and
hence also lie in \(\F_q\). Thus the rows form an \(\F_q\)-basis
of the code in~\eqref{eq:combine}, whose lift to \(K\) is the
code constructed above.

For two vectors \(\mathbf c,\mathbf c'\) over \(K\), denote the
corresponding components by \(\mathbf b,\mathbf w(j)\) and
\(\mathbf b',\mathbf w'(j)\). By Fourier inversion,
\[
\begin{aligned}
 \langle\mathbf c,\mathbf c'\rangle
 &=\sum_{j=0}^{n_1-1}\langle\mathbf w(j),\mathbf w'(-j)\rangle\\
 &=\langle\mathbf b,\mathbf b'\rangle+
      \sum_{j\in I}\langle\mathbf w(j),\mathbf w'(-j)\rangle .
\end{aligned}
\]
The last equality follows by applying the same identity to the
transform with root \(\beta^r\), since \(n_1/r\) is odd.
Opposite indices in \(I\) have the same constituent. Also,
taking duals commutes with field automorphisms. The code obtained
by replacing all constituents by their duals is therefore orthogonal
to \(\mathcal C\). Its dimension is \(n_0n_1-\dim\mathcal C\)
by the dimension formula and \(2\sum_{j\in J}h_j=n_1-n_1/r\).
This proves the assertion about the dual code.

Finally, let \(\mathbf c\ne\mathbf0\) be a codeword. If
\(\mathbf w(\pm q^t j)\ne\mathbf0\) for some \(j\in J\), then
each nonzero coordinate of this vector requires a nonzero entry in
a distinct row of \((c_{u,v})\). Since lifting and conjugation
preserve the minimum distance, we have
\[
 \wt(\mathbf c)\ge\wt(\mathbf w(\pm q^t j))\ge d(\mathcal C_j).
\]
If all the components indexed by \(I\) vanish, Fourier inversion gives
\[
 c_{u,v}=\sum_{i=0}^{n_1/r-1}w_u(ri)(\beta^r)^{-iv}
        =b_{u,\,v\bmod(n_1/r)} .
\]
Thus each coordinate of the nonzero vector \(\mathbf b\) is repeated
\(r\) times, and \(\wt(\mathbf c)\ge r d(\mathcal C_0)\).
This proves the first distance bound. Applying it to the dual
constituents proves the second one.
\end{proof}

\subsection{The Choice of the Constituent Codes}

Let \(m=3^r\) with \(r\ge2\), let \(\ell=3^s\) with \(s\ge0\),
and put \(n=2^m-1\). For \(k\ge1\), let \(p_k=2^{3^{k-1}}\).
We first construct self-dual cyclic codes of length \(2n\) over
the fields \(\F_{p_k}\).

\begin{lemma}\label{lem:parts}
There is a binary self-dual cyclic code \(\mathcal C_0\) of length
\(2n\) and minimum distance \(d_0\ge2^{(m+1)/2}\).
For every \(k\ge1\), there is a self-dual cyclic code
\(\mathcal C_k\) of length \(2n\) over \(\F_{p_k}\) with minimum
distance
\[
 d_k\ge
 \begin{cases}
  2^{(m-3^{k-1})/2}(p_k/2+1),&1\le k\le r,\\
  2^{m-1}+1,&k\ge r+1.
 \end{cases}
\]
\end{lemma}
\begin{proof}
First suppose \(1\le k\le r+1\). Put \(q=p_k\) and
\(a=m/3^{k-1}\). Then \(q^a=2^m\) and \(a\) is odd. Let
\[
 \rho=\frac{a(q-1)-1}{2}
     =\frac{a-1}{2}(q-1)+\frac q2-1.
\]
Since \(a(q-1)-1-\rho=\rho\), Lemma~\ref{puncdual} implies that
the dual of \(\mathcal R_q(\rho,a)^*\) is obtained by shortening
\(\mathcal R_q(\rho,a)\) at the origin. Thus
\(\mathcal R_q(\rho,a)^*\) is dual-containing. It is also cyclic
of length \(n\) when the nonzero points of \(\F_q^a\) are
identified with the successive powers of a primitive element of
\(\F_{q^a}\). Indeed, multiplication by this element is an invertible
\(\F_q\)-linear substitution and preserves the space of polynomials
of degree at most \(\rho\).

By Lemmas~\ref{punc} and~\ref{puncdual},
\[
\begin{aligned}
 d(\mathcal R_q(\rho,a)^*)&=(q/2+1)q^{(a-1)/2}-1,\\
 d\bigl((\mathcal R_q(\rho,a)^*)^\perp\bigr)
 &\ge(q/2+1)q^{(a-1)/2}.
\end{aligned}
\]
Since \((q/2+1)q^{(a-1)/2}\ge2\), Lemmas~\ref{lem:vanlint}
and~\ref{lem:lift} yield a self-dual cyclic code \(\mathcal C_k\)
of length \(2n\) with
\[
 d_k\ge(q/2+1)q^{(a-1)/2}
       =(p_k/2+1)2^{(m-3^{k-1})/2}.
\]
For \(k=1\), this is a binary code, and we take
\(\mathcal C_0=\mathcal C_1\).
For \(k=r+1\), we have \(a=1\), \(q=2^m\), and
\(d_{r+1}\ge2^{m-1}+1\).
Finally, if \(k>r+1\), then \(m\mid3^{k-1}\), so
\(\F_{2^m}\subseteq\F_{p_k}\). Lifting \(\mathcal C_{r+1}\)
to \(\F_{p_k}\) yields the required code with the same distance.
\end{proof}

We now specify the binary code. Let \(\alpha_0=1\), and for
\(1\le k\le s\), let \(\alpha_k\) be a primitive \(3^k\)th root
of unity. We have
\[
 \ord_{3^k}(2)=2\cdot3^{k-1},\qquad
 2^{3^{k-1}}\equiv-1\pmod{3^k}.
\]
Indeed, for any positive integer \(b\), the exponent of \(3\)
in \(4^b-1\) is \(1+\nu_3(b)\), where \(\nu_p(b)\) denotes the
exponent of the prime \(p\) in \(b\). This follows from the
binomial theorem, since cubing an integer congruent to \(1\)
modulo \(3\) increases the valuation of its difference from \(1\)
by one, and raising it to a power prime to \(3\) leaves the
valuation unchanged. It follows that \(4\) has order \(3^{k-1}\)
modulo \(3^k\). Since \(\ord_3(2)=2\) divides \(\ord_{3^k}(2)\),
the latter order is even and hence equals \(2\cdot3^{k-1}\).
Thus \(2^{3^{k-1}}\) has order two modulo \(3^k\) and is
therefore congruent to \(-1\) modulo \(3^k\). In particular,
\(\F_2(\alpha_k)=\F_{p_k^2}\) and
\(\alpha_k^{-1}=\alpha_k^{p_k}\). The minimal polynomial of
\(\alpha_k\) over \(\F_2\) is \(1+x^{3^{k-1}}+x^{2\cdot3^{k-1}}\),
since this polynomial vanishes at \(\alpha_k\) and has degree
\(\ord_{3^k}(2)\). These polynomials, together with \(x-1\),
are precisely the irreducible factors of \(x^\ell-1\) over
\(\F_2\). By Theorem~\ref{crt},
\[
 \F_2[x]/(x^\ell-1)\cong\F_2\oplus
       \bigoplus_{k=1}^s\F_{p_k^2},\qquad
 [g]\longmapsto (g(\alpha_k))_{k=0}^s .
\]

Since \(n\equiv1\pmod3\), we have \(\gcd(2n,\ell)=1\).
Index the coordinates by \((u,v)\in\Z_{2n}\times\Z_\ell\)
as above. For \(0\le u<2n\), let
\(g_u(x)=\sum_{v=0}^{\ell-1}c_{u,v}x^v\).
Let \(\widetilde{\mathcal C}_0=\mathcal C_0\) and, for \(k\ge1\),
let \(\widetilde{\mathcal C}_k\) be the lift of the code
\(\mathcal C_k\) in Lemma~\ref{lem:parts} to \(\F_{p_k^2}\).
Define
\begin{equation}\label{definition2}
 \mathcal C=\{\mathbf c\in\F_2^{2\ell n}:
 (g_u(\alpha_k))_{u=0}^{2n-1}\in\widetilde{\mathcal C}_k
 \text{ for }0\le k\le s\}.
\end{equation}

\begin{theorem}\label{thm:second}
Let \(m=3^r\) with \(r\ge2\), \(\ell=3^s\) with \(s\ge0\), and
\(N=2\ell(2^m-1)\). The code in~\eqref{definition2} is a binary
self-dual cyclic code with parameters \([N,N/2,d]\), where
\[
 d\ge\min\left\{\frac{5\ell}{18}2^{(m-1)/2},\,2^{m-1}+1\right\}.
\]
For \(\ell=m\) or \(3m\), we have
\(d\ge\frac{5}{36\sqrt2}\sqrt{N\log_2 N}\).
If \(\ell\) is the smallest power of three greater than or equal
to \((3/2)2^{(m-1)/2}\), then \(d>N^{2/3}/8\).
\end{theorem}

\begin{proof}
For \(s=0\), the code is \(\mathcal C_0\).
For \(s\ge1\), apply Lemma~\ref{lem:combine} with
\(q=2\), \(n_0=2n\), \(n_1=3^s\), and divisor \(3\).
The indices not divisible by \(3\) form a single orbit under
multiplication by \(2\), since \(\ord_{3^s}(2)=2\cdot3^{s-1}\).
Taking \(\beta=\alpha_s\), we may choose \(1\) as the orbit
representative, with \(h_1=3^{s-1}\). At this index we use the code
\(\mathcal C_s\) over \(\F_{p_s}\).
For binary \(g_u(x)\), we have
\[
 g_u(\alpha_s^{2^t})=g_u(\alpha_s)^{2^t},\qquad
 g_u(\alpha_s^{-1})=g_u(\alpha_s)^{p_s}.
\]
The lift of \(\mathcal C_s\) is invariant under coordinatewise
\(p_s\)th powering, since it has a generator matrix over
\(\F_{p_s}\). Thus the single condition at \(\alpha_s\)
in~\eqref{definition2} is equivalent to the conditions
in~\eqref{eq:combine} at all indices not divisible by \(3\).

For \(k<s\), the order of \(\alpha_k\) divides \(3^{s-1}\), so
\[
 g_u(\alpha_k)=
 \sum_{z=0}^{3^{s-1}-1}
 \bigl(c_{u,z}+c_{u,z+3^{s-1}}+c_{u,z+2\cdot3^{s-1}}\bigr)
 \alpha_k^z .
\]
The conditions for these \(k\) are precisely those on \(\mathbf b\)
in Lemma~\ref{lem:combine}, with \(s\) replaced by \(s-1\) in
\eqref{definition2}. Induction on \(s\) now proves cyclicity and
self-duality. At each step, if the component at \(\alpha_s\)
is nonzero, the codeword has weight at least \(d_s\).
Otherwise, its weight is three times that of the shorter word.
Consequently,
\[
 d\ge\min_{0\le k\le s}\{3^{s-k}d_k\}.
\]

Put \(x=2^{(m-1)/2}\). Then \(d_0/x\ge2\).
For \(1\le k\le r\), set \(a=3^{k-1}\). By Lemma~\ref{lem:parts},
\[
 \frac{d_k}{3^kx}\ge
 \frac{2^{(a-1)/2}+2^{-(a-1)/2}}{3a}.
\]
The right-hand side is \(2/3\) for \(k=1\) and \(5/18\) for
\(k=2\). For \(k\ge3\), we have \(a\ge9\) and
\(2^{(a-1)/2}\ge a\). The latter inequality holds at \(a=9\)
and is preserved when \(a\) increases by two.
Thus \(3^{s-k}d_k\ge5\ell x/18\) for \(0\le k\le\min\{r,s\}\).
For \(r+1\le k\le s\), Lemma~\ref{lem:parts} gives
\(3^{s-k}d_k\ge x^2+1\). This proves the first bound, including
the case \(s\le r\) in which the second range is empty.

For \(\ell=m\) or \(3m\), we have \(5\ell/18\le5m/6\le x\)
since \(m\ge9\). Also,
\(N<4\ell x^2\) and
\(\log_2 N<m+1+\log_2\ell\le2\ell\).
It follows that
\[
 d\ge\frac{5\ell x}{18}
   \ge\frac{5}{36\sqrt2}\sqrt{N\log_2 N}.
\]
Finally, for the prescribed power of three,
\(3x/2\le\ell<9x/2\). Using \(N<4\ell x^2\) again, we obtain
\[
 \frac{d^3}{N^2}>
 \min\left\{\frac{(5/18)^3\ell}{16x},\,
             \frac{x^2}{16\ell^2}\right\}
 \ge\min\left\{\frac{125}{62208},\,\frac1{324}\right\}
 >\frac1{512},
\]
as desired.
\end{proof}

\begin{remark}
The binary code in Theorem~\ref{thm:first} may also be used for
\(\mathcal C_0\) and \(\mathcal C_1\). Its minimum distance is at
least \(2^{(m+1)/2}\) for every odd \(m\ge9\), so the proof of
Theorem~\ref{thm:second} still applies.
\end{remark}

\begin{example}
Let \(m=27\). For \(\ell=81\), Theorem~\ref{thm:second} yields
a binary self-dual cyclic code with parameters
\[
 [162(2^{27}-1),\,81(2^{27}-1),\,d\ge184320].
\]
For the same \(m\), the smallest power of three at least
\((3/2)2^{13}\) is \(19683\). The resulting code has parameters
\[
 [5283615041082,\,2641807520541,\,d\ge44789760].
\]
\end{example}

\begin{example}
Let \(m=81\) and \(\ell=243\). The code in
Theorem~\ref{thm:second} has length \(N=486(2^{81}-1)\) and
minimum distance
\(d\ge135\cdot2^{39}>\lceil2\sqrt N\rceil=68558760101549\).
\end{example}

\section{The Third Construction}\label{sec:third}

In this section, we return to the lengths \(N=2(2^m-1)\) of the
first construction. We construct a dual-containing binary cyclic
code \(\mathcal C\) of length \(2^m-1\) by specifying its defining
set recursively. At each step we bound both \(d(\mathcal C)\) and
\(d(\mathcal C^\perp)\). By~\eqref{eq:liftd}, it suffices to
control the smaller of \(2d(\mathcal C)\) and \(d(\mathcal C^\perp)\).
For every odd \(m\ge3\), we obtain a binary self-dual cyclic code
with \(d>\frac18 N^{1-\varphi(m)/m}\). The key step is to bound
the product of the factors removed whenever the field is extended.

\subsection{General Construction Framework}

Let \(n_0,n_1\) be coprime odd positive integers with \(n_1>1\),
let \(r>1\) divide \(n_1\), and let \(q\) be a power of two.
Let \(\alpha\) and \(\beta\) be primitive \(n_0\)th and \(n_1\)th
roots of unity, respectively. Then \(\gamma=\alpha\beta\) is a
primitive \(n_0n_1\)th root of unity. We use the sets \(I,J\) and
the integers \(h_j\) defined in Section~\ref{sec:second}.
For \(k\in\Z_{n_0n_1}\), let \(i\) and \(j\) be its residues
modulo \(n_0\) and \(n_1\), respectively. With the coordinate
indexing of Lemma~\ref{lem:combine}, we have
\begin{equation}\label{cong}
 c(\gamma^k)=
 \sum_{u=0}^{n_0-1}\sum_{v=0}^{n_1-1}
 c_{u,v}\alpha^{iu}\beta^{jv}
 =\sum_{u=0}^{n_0-1}w_u(j)\alpha^{iu}.
\end{equation}
We now describe the defining set of the code in~\eqref{eq:combine}.
As in the binary case, a defining set over \(\F_q\) is closed
under multiplication by \(q\), and the defining set of the dual
is the complement of its negative.

\begin{theorem}\label{firstit}
Let \(\mathcal C_0\) be a dual-containing cyclic code of length
\(n_0n_1/r\) over \(\F_q\), with defining set \(T_0\) with respect
to \(\gamma^r\). For each \(j\in J\), let \(\mathcal C_j\) be a
dual-containing cyclic code of length \(n_0\) over \(\F_{q^{h_j}}\),
with defining set \(T_j\) with respect to \(\alpha\).
Then there is a dual-containing cyclic code \(\mathcal C\) of
length \(n_0n_1\) over \(\F_q\) with defining set
\begin{equation}\label{eq:recset}
 T=rT_0\ \cup\
 \bigcup_{\substack{j\in J,\,\eta\in\{1,-1\}\\0\le t<h_j}}
 \{(q^t i,\eta q^t j):i\in T_j\}
\end{equation}
with respect to \(\gamma\). Here
\(rT_0=\{rk\bmod n_0n_1:k\in T_0\}\), and the pairs in the union
are identified with residues modulo \(n_0n_1\) by the Chinese
Remainder Theorem. The dimension is
\(\dim\mathcal C_0+\sum_{j\in J}2h_j\dim\mathcal C_j\), and
\[
\begin{aligned}
 d(\mathcal C)&\ge\min\left\{r d(\mathcal C_0),\
                          \min_{j\in J}d(\mathcal C_j)\right\},\\
 d(\mathcal C^\perp)&\ge\min\left\{r d(\mathcal C_0^\perp),\
                          \min_{j\in J}d(\mathcal C_j^\perp)\right\}.
\end{aligned}
\]
\end{theorem}

\begin{proof}
The map \(k\mapsto rk\bmod n_0n_1\) from \(\Z_{n_0n_1/r}\)
is a bijection onto the multiples of \(r\). Indeed, \(rk\equiv rk'\)
modulo \(n_0n_1\) if and only if \(k\equiv k'\) modulo \(n_0n_1/r\).
This remains valid when \(r\) and \(n_0n_1/r\) have a common prime
divisor. Since \(r\mid n_1\), an index is divisible by \(r\)
if and only if its second coordinate is divisible by \(r\).
Every other second coordinate has a unique representation
\(\eta q^t j\) as in~\eqref{eq:recset}.
Thus all the sets in this union, including \(rT_0\), are disjoint.

Multiplication by \(q\) preserves \(rT_0\) and increases \(t\) by
one in the remaining sets. At \(t=h_j-1\), we use
\(q^{h_j}j\equiv\pm j\pmod{n_1}\) and \(q^{h_j}T_j=T_j\).
Hence \(qT=T\). Moreover, the sets of first coordinates at the
opposite indices \(\pm q^t j\) are both \(q^tT_j\).
Since \(T_j\cap(-T_j)=\varnothing\) for every \(j\in J\)
and \(T_0\cap(-T_0)=\varnothing\), we have \(T\cap(-T)=\varnothing\).

We next verify that \(T\) defines exactly the code
in~\eqref{eq:combine}. Take a common extension containing both
\(\alpha\) and \(\beta\). For an index \(rk\), we group the
terms by the residue of \(v\) modulo \(n_1/r\) to obtain
\[
 c(\gamma^{rk})=
 \sum_{u=0}^{n_0-1}\sum_{z=0}^{n_1/r-1}
 b_{u,z}(\alpha^r)^{ku}(\beta^r)^{kz}
 =b((\gamma^r)^k).
\]
Here \(b(x)\) is the polynomial corresponding to \(\mathbf b\).
Thus vanishing on \(rT_0\) is equivalent to the condition on
\(\mathbf b\). For a second coordinate \(\eta q^t j\),
\eqref{cong} shows that the remaining conditions are
\[
 \sum_{u=0}^{n_0-1}w_u(\eta q^t j)\alpha^{q^t i u}=0
 \qquad (i\in T_j).
\]
These are precisely the defining equations for
\(\widetilde{\mathcal C}_j^{[q^t]}\), obtained by raising the
defining equations of \(\widetilde{\mathcal C}_j\) to the
\(q^t\)th power. The dimension formula and both distance bounds
now follow from Lemma~\ref{lem:combine}.

The same description applies to the defining set of the dual
code. On the multiples of \(r\), taking the complement of the
negative replaces \(T_0\) by \(\Z_{n_0n_1/r}\setminus(-T_0)\).
For a second coordinate \(\eta q^t j\), the first coordinates become
\[
 \Z_{n_0}\setminus(-q^tT_j)
 =q^t\bigl(\Z_{n_0}\setminus(-T_j)\bigr).
\]
This also verifies directly that the same recursion applies to the
dual sets, even though they need not be disjoint from their negatives.
\end{proof}

We will use the following choice whenever a length \(a\) divides
\(q-1\). Take the cyclic code of length \(a\) over \(\F_q\)
with defining set \(\{1,\ldots,(a-1)/2\}\). Its dual has defining
set \(\{0,1,\ldots,(a-1)/2\}\), so the code is dual-containing and
its dimension is \((a+1)/2\). The minimum distance and the dual
distance are at least \((a+1)/2\) and \((a+3)/2\), respectively.
Indeed, if a word of weight \(w\) vanishes at \(w\) consecutive
powers of a primitive \(a\)th root, then its nonzero coordinates
satisfy a homogeneous system with a nonsingular scaled Vandermonde
matrix. This is impossible for \(w>0\). For \(a=1\), we use the full
space, whose minimum distance is \(1\) and whose dual is the zero
code of minimum distance \(+\infty\).

\begin{corollary}\label{cor:single}
Suppose that for every divisor \(e>1\) of \(n_1\), the order
\(\ord_e(2)\) is odd and \(n_0\mid 2^{\ord_e(2)}-1\).
Let \(\mathcal C_0\) be a dual-containing binary cyclic code
with parameters \([n_0,k_0,d_0]\) and dual distance \(d_0^\perp\).
Then there is a dual-containing binary cyclic code of length
\(n_0n_1\) and dimension \(k_0+(n_0+1)(n_1-1)/2\) satisfying
\[
 d\ge\min\{n_1d_0,(n_0+1)/2\},\qquad
 d^\perp\ge\min\{n_1d_0^\perp,(n_0+3)/2\}.
\]
\end{corollary}
\begin{proof}
Take \(q=2\) and \(r=n_1\) in Theorem~\ref{firstit}. For \(j\in J\),
put \(e=n_1/\gcd(n_1,j)\). A power of \(2\) cannot equal \(-1\)
modulo \(e\), since \(\ord_e(2)\) is odd and \(e>1\) is odd.
Thus \(h_j=\ord_e(2)\) and \(n_0\mid 2^{h_j}-1\).
We may take \(T_j=\{1,\ldots,(n_0-1)/2\}\) for each \(j\in J\).
The result follows from Theorem~\ref{firstit} and
\(\sum_{j\in J}2h_j=n_1-1\).
\end{proof}

In particular, by~\eqref{eq:liftd}, the resulting self-dual cyclic
code of length \(2n_0n_1\) has minimum distance at least
\(\min\{n_1\min\{2d_0,d_0^\perp\},(n_0+3)/2\}\).
More generally, we may start with any binary self-dual cyclic code
of length \(2n_0\) and distance \(d_0\). Apply Lemma~\ref{lem:combine}
with \(2n_0\) in place of \(n_0\) and \(r=n_1\). For the other
constituents, apply Lemmas~\ref{lem:vanlint} and~\ref{lem:lift} to
the codes of length \(n_0\) used in Corollary~\ref{cor:single}.
The resulting self-dual cyclic codes have minimum distance
at least \((n_0+3)/2\).
We thus obtain a binary self-dual cyclic code of length \(2n_0n_1\)
with distance at least \(\min\{n_1d_0,(n_0+3)/2\}\).

For example, suppose that this extension can be applied successively
with factors \(n_1,\ldots,n_{h-1}\), starting from the length-\(2n_0\)
code generated by \(x^{n_0}+1\). Put \(N=2\prod_{i=0}^{h-1}n_i\).
In the lower bound on the final minimum distance, the initial
distance \(2\) contributes \(N/n_0\) after multiplication by
all the added factors. The term introduced at step \(i\) is
at least \((\prod_{j<i}n_j)/2\) and is multiplied by all
subsequent factors. Thus the final minimum distance is at least
\(\min\{N/n_0,\min_{1\le i<h}N/(4n_i)\}\).

The divisibility assumption in Corollary~\ref{cor:single} permits
the same consecutive defining set at every nonzero second coordinate
up to conjugation. In general this assumption need not hold.
We next apply Theorem~\ref{firstit} recursively to construct the
constituents over the required fields.

\subsection{The Choice of the Defining Set}

Let \(m\ge3\) be odd and \(n=2^m-1\). We first write \(n\)
as a product of pairwise coprime integers greater than one.
We call \(\ord_b(2)\) the order of a factor \(b\). We may take
the full prime powers dividing \(n\) as the factors. We may also
group several of them into a single factor \(n_1\) provided that
\(\ord_p(2)=\ord_{n_1}(2)\) for every prime \(p\mid n_1\).

Such a factorization can be obtained without a complete prime
factorization of \(n\). First remove from \(n\) the full powers
of the primes dividing \(m\), keeping each nontrivial power as a
separate factor. Next, consider the divisors \(b>1\) of \(m\)
in increasing order. For each \(b\), compute the gcd of the
remaining integer and \(2^b-1\). If the gcd exceeds one, retain
it as a factor and divide the remaining integer by this gcd.
To see why this works, let \(p\mid n\) be a prime with
\(p\nmid m\) and put \(f=\ord_p(2)\). The first gcd divisible
by \(p\) occurs at \(b=f\). Since
\[
 \frac{2^m-1}{2^f-1}=\sum_{i=0}^{m/f-1}2^{fi}
 \equiv m/f\not\equiv0\pmod p,
\]
this gcd contains the full power of \(p\) dividing \(n\).
Thus all the factors obtained are pairwise coprime. Each nontrivial
gcd obtained at \(b\) has order \(b\), as does every one of its
prime divisors.

At an intermediate step we construct a dual-containing cyclic code
of length \(a\mid n\) over \(\F_{2^s}\), where \(s\mid m\).
Initially \(a=n\) and \(s=1\). The construction proceeds as follows.

\begin{itemize}
\item If \(a\mid 2^s-1\), take the defining set
\(\{1,\ldots,(a-1)/2\}\), which is empty when \(a=1\).
By the argument preceding Corollary~\ref{cor:single}, the minimum
distance and dual distance of this code are at least
\((a+1)/2\) and \((a+3)/2\), respectively.

\item Otherwise, among the current factors of \(a\) whose orders
do not divide \(s\), choose \(n_1\) with the largest order
\(u=\ord_{n_1}(2)\). In case of a tie, choose the largest such
factor. This choice is possible since \(\ord_a(2)\) is the
least common multiple of the orders of the factors. Put \(n_0=a/n_1\).
If \(n_1=p^e\) is a prime power, take \(r=p\). Otherwise, take
\(r=n_1\). A prime power can be recognized by integer root
extraction and primality testing.

Apply Theorem~\ref{firstit} with \(q=2^s\).
For \(\mathcal C_0\), apply the construction recursively at
length \(a/r\) over \(\F_{2^s}\). Replace \(n_1\) by \(n_1/r\)
if this quotient exceeds one, and remove \(n_1\) otherwise.
For all \(j\in J\), use the same code obtained by applying the
construction recursively at length \(n_0\) over
\(\F_{2^{\lcm(s,u)}}\) after removing \(n_1\).
Use the primitive roots specified in Theorem~\ref{firstit}
to combine the resulting defining sets by~\eqref{eq:recset}.
\end{itemize}

To justify the field in the second branch, let \(j\in I\) and
\(e=n_1/\gcd(n_1,j)\). If \(n_1=p^b\) and \(r=p\), then
\(p\nmid j\) and \(e=n_1\). Otherwise, \(e>1\) divides
\(n_1\), and every prime divisor \(p\) of \(e\) satisfies
\(u=\ord_p(2)\mid\ord_e(2)\mid\ord_{n_1}(2)=u\).
Thus in both cases \(\ord_e(2)=u\).
Since \(u\mid m\) is odd, \(2^{st}\) cannot equal \(-1\) modulo
\(e\). It follows that
\[
 h_j=\min\{t\ge1:u\mid st\}
     =\frac{u}{\gcd(s,u)},\qquad s h_j=\lcm(s,u).
\]
In particular, the extension degree \(s h_j\) over \(\F_2\)
still divides \(m\). All the required roots and fields can be
taken in \(\F_{2^m}\). If a primitive \(a\)th root \(\gamma\)
has already been fixed, the decomposition \(\gamma=\alpha\beta\)
used in Theorem~\ref{firstit} is obtained by raising \(\gamma\)
to the two residues corresponding to \((1,0)\) and \((0,1)\)
modulo \(n_0,n_1\), respectively. We use \(\gamma^r\) for the
recursive call at length \(a/r\) and \(\alpha\) for the one at
length \(n_0\).

Both \(a/r\) and \(n_0=a/n_1\) are strictly smaller than \(a\),
so this procedure terminates. Even when \(r=n_1\), the two
branches are distinguished by their fields, since \(u\nmid s\).
By Theorem~\ref{firstit}, the resulting defining set at every
step is closed under multiplication by \(2^s\) and is disjoint
from its negative. In particular, at the initial step the set
defines a dual-containing binary cyclic code \(\mathcal C\)
of length \(n\). Let \(g(x)\) and \(h(x)\) be its generator and
check polynomials, respectively. By Lemmas~\ref{lem:vanlint}
and~\ref{lem:lift}, the cyclic code \(\mathcal C'\) generated
by \(g(x)h^*(x)\) has length \(N=2n\) and is binary self-dual.

We next derive a lower bound on \(d=d(\mathcal C')\).
Let \(\mathcal D\) be the code at any step of the recursion.
At a nonterminal step, the constituents \(\mathcal C_j\), \(j\in J\),
are identical. Thus, for any \(j\in J\), Theorem~\ref{firstit} gives
\[
\begin{aligned}
 &\min\{2d(\mathcal D),d(\mathcal D^\perp)\}\\
 &\quad\ge\min\bigl\{
 r\min\{2d(\mathcal C_0),d(\mathcal C_0^\perp)\},\,
 \min\{2d(\mathcal C_j),d(\mathcal C_j^\perp)\}\bigr\}.
\end{aligned}
\]
At a terminal step of length \(a\), the bounds on the minimum
distance and the dual distance imply
\[
 \min\{2d(\mathcal D),d(\mathcal D^\perp)\}
 \ge\min\{a+1,(a+3)/2\}=(a+3)/2.
\]
This also holds for \(a=1\), when the left-hand side is \(2\).
We call the first branch a repetition step and the second branch
a projection step, according to the two cases in the proof of
Lemma~\ref{lem:combine}. For a path \(\pi\) from the initial
step to a terminal step,
let \(R_\pi\) be the product of the divisors \(r\) used on
the repetition steps and \(P_\pi\) the product of the factors
\(n_1\) used on the projection steps. An empty product is taken
to be \(1\). The terminal length on this path is \(n/(R_\pi P_\pi)\).
Iterating these bounds along each path and applying~\eqref{eq:liftd},
we obtain
\begin{equation}\label{eq:path}
 d\ge\min_\pi\frac{R_\pi}{2}
       \left(\frac{n}{R_\pi P_\pi}+3\right)
   =\min_\pi\frac{n/P_\pi+3R_\pi}{2}.
\end{equation}

\subsection{The Minimum Distance of the Third Construction}

By~\eqref{eq:path}, it suffices to bound \(P_\pi\) from above
for every path \(\pi\). Let \(\varphi\) denote Euler's totient
function and \(\Phi_v(x)\) the \(v\)th cyclotomic polynomial.

\begin{lemma}\label{lem:products}
For every path \(\pi\) in the third construction, we have
\[
 P_\pi<2^{\varphi(m)+1}.
\]
\end{lemma}
\begin{proof}
We first show that \(\Phi_v(2)<2^{\varphi(v)+1}\) for every
integer \(v>1\). Applying M\"obius inversion to
\(2^v-1=\prod_{b\mid v}\Phi_b(2)\) and
\(v=\sum_{b\mid v}\varphi(b)\), we obtain
\[
 \frac{\Phi_v(2)}{2^{\varphi(v)}}
 =\prod_{b\mid v}(1-2^{-b})^{\mu(v/b)},
\]
where \(\mu\) is the M\"obius function. We use the inequality
\(\prod_i(1-x_i)\ge1-\sum_i x_i\) for any finite collection
of numbers \(x_i\in[0,1]\).
If \(\mu(v)\ne-1\), all factors in the denominator have
\(b\ge2\), so their product exceeds
\(1-\sum_{b\ge2}2^{-b}=1/2\).
If \(\mu(v)=-1\), then \(v\) is squarefree. Let \(p\) be its
smallest prime divisor. Since \(\mu(v/p)=1\), the numerator is at
most \(1-2^{-p}\). The denominator contains the factor \(1/2\)
corresponding to \(b=1\). All its other factors have \(b>p\),
so their product exceeds \(1-\sum_{b>p}2^{-b}=1-2^{-p}\).
In both cases the ratio is less than \(2\).

Next, consider a factor \(n_1\) used in a projection step and
put \(u=\ord_{n_1}(2)\). We claim that
\[
 n_1<2^{\varphi(u)+1}.
\]
Suppose first that \(\ord_p(2)=u\) for every prime \(p\mid n_1\).
Since \(n_1\mid 2^u-1=\prod_{b\mid u}\Phi_b(2)\) and no such
prime divides \(2^b-1\) for any proper divisor \(b\) of \(u\),
we have \(n_1\mid\Phi_u(2)\). The claim follows.

Otherwise, by the choice of factors, \(n_1=p^e\) for some prime
\(p\) with \(f=\ord_p(2)<u\). Write \(u=fv\). As above, the full
power of \(p\) dividing \(2^f-1\) divides \(\Phi_f(2)\). Moreover,
\[
 e\le\nu_p(2^{fv}-1)=\nu_p(2^f-1)+\nu_p(v).
\]
Indeed, for \(z>1\) with \(z\equiv1\pmod p\), the binomial theorem
gives \(\nu_p(z^p-1)=\nu_p(z-1)+1\) since \(p\) is odd, while
\(\nu_p(z^k-1)=\nu_p(z-1)\) if \(p\nmid k\). Applying these
identities to the prime factors of \(v\) proves the equality.
Thus \(p^e\mid v\Phi_f(2)\). Since \(f,v>1\) are odd, we have
\(v\mid 2^{\varphi(v)}-1\) by Euler's theorem and
\[
 \varphi(u)\ge\varphi(f)\varphi(v)\ge\varphi(f)+\varphi(v).
\]
The first inequality follows from the product formula for \(\varphi\),
and the second from \(\varphi(f),\varphi(v)\ge2\). Consequently,
\[
 n_1\le v\Phi_f(2)<2^{\varphi(v)+\varphi(f)+1}
 \le 2^{\varphi(u)+1}.
\]

Finally, fix a path \(\pi\). We prove by induction that the
product of the projection factors up to any point on \(\pi\)
is less than \(2^{\varphi(s)+1}\), where \(s\) is the extension
degree over \(\F_2\) at that point.
Before the first projection step we have \(s=1\), since repetition
steps leave \(s\) unchanged. The first projection step replaces
\(s\) by \(u\), so the claim follows from the bound on \(n_1\).

Immediately after the first projection, every remaining factor
has order at most \(s\). Indeed, all factors were eligible at
that step, and we chose a factor of maximum order.
A repetition step can only remove
a factor or replace it by a divisor, whose order divides the
original order. A projection step removes a factor and increases
\(s\). Thus, just before any subsequent projection step, we have
\(u\le s\) and \(u\nmid s\). It follows that \(s\) and \(u\)
are distinct proper divisors of \(\ell=\lcm(s,u)\).

For any proper divisor \(b\) of the odd integer \(\ell\), we have
\(\varphi(b)\le\varphi(\ell)/2\), with equality only if
\(b=\ell/3\) and \(3\nmid b\). Indeed, removing a prime factor
\(p\) divides the totient by \(p\) or \(p-1\). Equality cannot
hold for both \(s\) and \(u\). Hence
\[
 \varphi(s)+\varphi(u)+1\le\varphi(\ell).
\]
By the induction hypothesis and the bound on \(n_1\), the product
after this projection step is less than
\[
 2^{\varphi(s)+1}2^{\varphi(u)+1}\le2^{\varphi(\ell)+1}.
\]
Repetition steps leave both the product and \(s\) unchanged.
This proves the induction, including the case \(P_\pi=1\) of
no projection steps. Since the final extension degree \(s\)
divides \(m\), we have \(\varphi(s)\le\varphi(m)\), as required.
\end{proof}

\begin{theorem}\label{thirdcons}
Let \(m\ge3\) be odd and \(N=2(2^m-1)\). The code \(\mathcal C'\)
in the third construction is a binary self-dual cyclic code with
parameters \([N,N/2,d]\), where
\[
 d>\frac{N}{8\cdot2^{\varphi(m)}}
   >\frac18 N^{1-\varphi(m)/m}.
\]
For every fixed \(\epsilon>0\), there exists an odd multiple \(M\)
of \(105\) such that \(d\ge N^{1-\epsilon}\) for all sufficiently
large \(m\equiv M\pmod{2M}\).
\end{theorem}
\begin{proof}
Since \(R_\pi\ge1\) for every path \(\pi\), it follows from
\eqref{eq:path} and Lemma~\ref{lem:products} that
\[
 d\ge\min_\pi\frac{n/P_\pi+3R_\pi}{2}
   >\frac{n}{2^{\varphi(m)+2}}+\frac32
   =\frac{N}{8\cdot2^{\varphi(m)}}+\frac32.
\]
The second inequality in the statement follows from
\(2^{\varphi(m)}<N^{\varphi(m)/m}\), since \(N>2^m\).

Fix \(\epsilon>0\). Choose \(M\) to be the product of the first
\(j\) odd primes for some \(j\ge3\) such that
\(\varphi(M)/M<\epsilon/2\). Such an \(M\) exists since
\[
 \prod_{p\le y}\left(1-\frac1p\right)^{-1}
 \ge\sum_{k\le y}\frac1k\longrightarrow\infty,
\]
where the product is over primes. Indeed, the expansion of this
product of geometric series contains \(1/k\) for every positive
integer \(k\le y\). Omitting the factor for \(p=2\) halves the
product for \(y\ge2\).
For \(m\equiv M\pmod{2M}\), we have \(M\mid m\) and hence
\[
 \frac{\varphi(m)}m=\prod_{p\mid m}\left(1-\frac1p\right)
 \le\frac{\varphi(M)}M<\frac{\epsilon}{2}.
\]
Thus \(d>\frac18 N^{1-\epsilon/2}\ge N^{1-\epsilon}\) as soon as
\(N^{\epsilon/2}\ge8\).
\end{proof}

\begin{remark}\label{rem:odd-primes}
The progression in Theorem~\ref{thirdcons} has density \(1/(2M)\)
in the positive integers and relative density \(1/M\) among the odd
integers. If \(m\) is the product of the first \(j\) odd primes,
the same argument shows that \(\varphi(m)/m\to0\) as \(j\to\infty\).
Together with \(d\le N\), the bound in Theorem~\ref{thirdcons}
then implies \(d=N^{1-o(1)}\).
\end{remark}

\Needspace{7\baselineskip}
\begin{corollary}
For every sufficiently large \(X\), at least \(X^{1-o(1)}\) odd
integers \(m\in[X,2X]\) yield binary self-dual cyclic codes of
length \(N=2(2^m-1)\) with
\[
 d\ge N^{1-(2+o(1))/\ln\ln X}.
\]
Both error terms tend to zero as \(X\to\infty\), uniformly in the
indicated exponents.
\end{corollary}
\begin{proof}
Let \(y=\ln X/(\ln\ln X)^2\) and \(M=\prod_{3\le p\le y}p\),
where the product is over primes. Since
\(\ln M\le y\ln y=o(\ln X)\), there are at least
\(X/(2M)-1=X^{1-o(1)}\) odd multiples of \(M\) in \([X,2X]\).
For each such \(m\), the estimate in the proof of
Theorem~\ref{thirdcons} implies
\[
 \frac{\varphi(m)}m\le\frac{\varphi(M)}M
 \le\frac{2}{\sum_{j\le y}1/j}
 \le\frac{2}{\ln y}
 =\frac{2+o(1)}{\ln\ln X}.
\]
Here \(\ln y=\ln\ln X-2\ln\ln\ln X\).
Since \(N>2^m\ge2^X\), we have
\[
 \frac18=N^{-3/\log_2 N}>N^{-3/X}.
\]
The result follows from Theorem~\ref{thirdcons} and
\(3/X=o(1/\ln\ln X)\).
\end{proof}

\begin{remark}\label{rem:odd-product}
Zheng, Fang, and Qiu~\cite[Sec.~VI]{ZhengFangQiu} asked whether
\(\limsup_{n\to\infty}(d\cdot d^\perp/n)\) can exceed \(2\) for
a family of binary cyclic codes of dimension close to \(n/2\)
and, more generally, how large this limit superior can be.
The third construction resolves both questions even for
\(n=2^m-1\) and dimension \((n+1)/2\).

Let \(m\ge3\) be odd and let \(\mathcal C\) be the dual-containing
binary cyclic code of length \(n=2^m-1\) used to construct
\(\mathcal C'\) in Theorem~\ref{thirdcons}.
The cardinality of every nonzero \(2\)-cyclotomic coset \(C_i\)
modulo \(n\) divides \(m\) and is therefore odd. If \(C_i\)
were equal to \(-C_i\), negation would partition \(C_i\) into
pairs of distinct elements because \(n\) is odd. Hence \(C_i\ne-C_i\).

Since \(T(\mathcal C)\cap(-T(\mathcal C))=\varnothing\),
\(T(\mathcal C)\) contains at most one coset from each pair
\(\{C_i,-C_i\}\) with \(i\ne0\). Adjoin one coset from each
pair not yet represented in \(T(\mathcal C)\).
The resulting defining set \(T'\) satisfies
\[
 T'\cap(-T')=\varnothing,\qquad T'\cup(-T')=\Z_n\setminus\{0\}.
\]
The binary cyclic code \(\mathcal D\) with defining set \(T'\)
therefore has dimension \(n-|T'|=(n+1)/2\).
Moreover, \(T(\mathcal D^\perp)=T'\cup\{0\}\) and
\(T(\mathcal C)\subseteq T'\), so
\(\mathcal D^\perp\subseteq\mathcal D\subseteq\mathcal C\).
It follows from~\eqref{eq:liftd} that
\[
 d(\mathcal D^\perp)\ge d(\mathcal D)\ge d(\mathcal C)
 \ge \tfrac12 d(\mathcal C').
\]
Take \(m\) to be the product of the first \(j\) odd primes.
By Remark~\ref{rem:odd-primes}, \(d(\mathcal C')=(2n)^{1-o(1)}\)
as \(j\to\infty\). Since both distances of \(\mathcal D\) are
at most \(n\), we obtain
\[
 d(\mathcal D)d(\mathcal D^\perp)=n^{2-o(1)},\qquad
 \frac{d(\mathcal D)d(\mathcal D^\perp)}{n}\longrightarrow\infty.
\]
\end{remark}

\begin{example}
Let \(m=105\), \(n=2^{105}-1\), and \(N=2n\).
Since \(\varphi(105)=48\), Theorem~\ref{thirdcons} gives
\(d>N/(8\cdot2^{48})\). We obtain a sharper bound from
\eqref{eq:path} by using the full prime powers dividing \(n\)
separately. These prime powers and their orders are
\[
\setlength{\arraycolsep}{3.8pt}
\begin{array}{c|rrrrrrrrrr}
 n_1&49&31&71&127&151&337&29191&106681&122921&152041\\ \hline
 \ord_{n_1}(2)&21&5&35&7&15&21&105&105&35&105
\end{array}
\]
The entries in the first row multiply to \(n\). Each stated
order \(u\) can be checked by verifying \(2^u\equiv1\pmod{n_1}\)
and \(2^{u/p}\not\equiv1\pmod{n_1}\) for every prime \(p\mid u\).
After a repetition step at \(49\), the remaining factor \(7\)
has order \(3\). If a projection step uses a factor of order
\(105\), that step is the only projection on the path, and
\(P_\pi\le152041\). Otherwise, all three factors of order \(105\)
are used on repetition steps, so
\[
 R_\pi\ge29191\cdot106681\cdot152041=473474689919911.
\]
Since \(105\) is squarefree, each projection step introduces at
least one new prime divisor into \(s\). At each projection step
we choose an eligible factor of maximum order. All factors of
that order then become ineligible, and repetition steps cannot
increase any order. Thus the orders at successive projection
steps strictly decrease. If there are at most two projection
steps, then \(P_\pi\le122921\cdot337\),
as these are the two largest remaining factors. If there are three,
the first order must be a prime. The only possible sequence is
then \(7,5,3\), giving \(P_\pi\le127\cdot31\cdot7<122921\cdot337\).

Consequently, by~\eqref{eq:path},
\[
\begin{aligned}
 d&\ge\min\left\{\frac{n/152041+3}{2},\
       \frac{n/(122921\cdot337)+3\cdot473474689919911}{2}\right\}\\
  &=489624976932586373157718>N^{0.742}.
\end{aligned}
\]
The second term is the minimum in~\eqref{eq:path}. Indeed, take
repetition steps at the three factors of order \(105\) and then a
projection step at \(122921\). Now \(s=35\), so the factor \(71\)
is ineligible. Of the two factors of order \(21\), we choose
the larger one, \(337\). Projecting at \(337\) increases the
extension degree to \(s=\lcm(35,21)=105\), so the path terminates.
\end{example}

\Needspace{13\baselineskip}
\begin{remark}
We compare the first and third constructions at the same length
\(N=2(2^m-1)\) for odd \(m\ge9\).

If \(m\) is prime, every divisor \(e>1\) of \(2^m-1\) satisfies
\(\ord_e(2)=m\), since this order divides \(m\) and exceeds one.
Moreover, \(2^m-1\) cannot be a proper power. Indeed, if
\(2^m-1=x^k\) with \(x,k>1\), then \(k\) is odd since
\(2^m-1\equiv3\pmod4\), and \((x^k+1)/(x+1)>1\) is an odd
divisor of \(2^m\), a contradiction. If we take \(2^m-1\) as
a single factor, then \(n_1=r=2^m-1\) and \(n_0=1\).
Both shorter codes have length one and empty defining sets.
Hence the defining set in~\eqref{eq:recset} is empty, so
\(\mathcal C=\F_2^{2^m-1}\). By~\eqref{eq:liftd}, the resulting
self-dual cyclic code has minimum distance \(2\). When \(2^m-1\)
is composite, a finer factorization may produce a code with
larger minimum distance.
For \(m=13\), however, \(8191\) is prime. Indeed, a prime divisor
at most \(\sqrt{8191}\) would be congruent to \(1\) modulo \(26\),
and neither \(53\) nor \(79\) divides \(8191\).
At this length, the first construction gives \(d\ge246\).

If \(105\mid m\), then
\(\varphi(m)/m\le\varphi(105)/105=16/35\).
The third construction therefore yields
\[
 d>\frac18 N^{19/35}>2\sqrt N,
\]
where the last inequality follows from
\(N^{3/70}>2^{3m/70}\ge2^{9/2}>16\).
By Lemma~\ref{lem:seed}, the BCH code in the first construction
contains \(\mathcal R((m-1)/2,m)^*\), whose minimum distance is
\(2^{(m+1)/2}-1\) by Lemma~\ref{punc}. Hence~\eqref{eq:liftd}
bounds the minimum distance of the first self-dual cyclic code
from above by \(2\sqrt{N+2}-2<2\sqrt N\).
Thus the third construction has strictly larger minimum distance
at every one of these lengths.

The two constructions can also be combined. Whenever a shorter
length in the recursion is \(2^w-1\) for odd \(w\ge9\), we can
lift the dual-containing BCH code in Lemma~\ref{lem:seed} to
the required field. Lifting preserves both distances. We may
therefore stop at this step if the lower bound in
Theorem~\ref{thm:first} exceeds the bound obtained by continuing
the recursion.
\end{remark}

\section{Conclusion}\label{sec:conclusion}

We presented three constructions of binary self-dual cyclic codes
with large minimum distance. All these codes have rate \(1/2\).
Since \(d=d^\perp\), the distance bounds also ensure that the
product \(d\cdot d^\perp\) is large. Our main results are as follows.
\begin{itemize}
\item For every odd \(m\ge9\), the first construction yields a code
of length \(N=2(2^m-1)\) for which the lower bound on \(d^2/N\)
tends to \(4\) as \(m\to\infty\).
\item The second construction yields an infinite family of codes
of length \(N=2\ell(2^m-1)\) with \(d>N^{2/3}/8\), where \(m\)
and \(\ell\) are powers of three.
\item For every odd \(m\ge3\), the third construction yields a code
of length \(N=2(2^m-1)\) with
\[
 d>\frac{N}{8\cdot2^{\varphi(m)}}
   >\frac18 N^{1-\varphi(m)/m}.
\]
Consequently, for every fixed \(\epsilon>0\), we have
\(d\ge N^{1-\epsilon}\) for all sufficiently large odd multiples
of a suitable odd integer \(M\).
\end{itemize}

\Needspace{9\baselineskip}
In the third construction, if \(m\) is the product of the first
\(j\) odd primes, then \(d=N^{1-o(1)}\) as \(j\to\infty\).
This raises the following question.

\noindent\textbf{Open Problem.}
Does there exist an infinite family of binary self-dual cyclic
codes with minimum distance \(d=\Omega(N)\)?

\medskip
Since every self-dual code has rate \(1/2\), any such family would
be asymptotically good. An affirmative answer would therefore
settle the long-standing question of whether asymptotically good
binary cyclic codes exist, even under the additional constraint
of self-duality.


\begin{thebibliography}{99}
	\bibitem{AssmusKey} E. F. Assmus, Jr., and J. D. Key, ``Polynomial codes and finite geometries,'' in \emph{Handbook of Coding Theory}, vol. 2, V. S. Pless and W. C. Huffman, Eds. Amsterdam, The Netherlands: Elsevier, 1998, pp. 1269--1343.
	\bibitem{BoseRayChaudhuri} R. C. Bose and D. K. Ray-Chaudhuri, ``On a class of error correcting binary group codes,'' \emph{Information and Control}, vol. 3, no. 1, pp. 68--79, Mar. 1960.
	\bibitem{CarletGraphIndicators}
	C. Carlet,
	``Handling vectorial functions by means of their graph indicators,''
	\emph{IEEE Transactions on Information Theory},
	vol. 66, no. 10, pp. 6324--6339, Oct. 2020.
	\bibitem{ChenDing} H. Chen and C. Ding, ``Self-dual cyclic codes with square-root-like lower bounds on their minimum distances,'' \emph{IEEE Transactions on Information Theory}, vol. 71, no. 4, pp. 2389--2396, Apr. 2025.
	\bibitem{ChenWu}
	H. Chen and Y. Wu, ``Cyclic and negacyclic codes with optimal and best
	known minimum distances,'' \emph{IEEE Transactions on Information Theory},
	vol. 70, no. 12, pp. 8628--8635, Dec. 2024.
	\bibitem{ChenSunXieEtAl}
	T. Chen, Z. Sun, C. Xie, H. Chen, and C. Ding, ``Two classes of
	constacyclic codes with a square-root-like lower bound,''
	\emph{IEEE Transactions on Information Theory},
	vol. 70, no. 12, pp. 8734--8745, Dec. 2024.
	\bibitem{ChenXie}
	H. Chen and C. Xie, ``A new upper bound for linear codes and vanishing
	partial weight distributions,'' \emph{IEEE Transactions on Information Theory},
	vol. 70, no. 12, pp. 8713--8722, Dec. 2024.

	\bibitem{DingComposite} C. Ding, ``Cyclotomic constructions of cyclic codes with length being the product of two primes,'' \emph{IEEE Transactions on Information Theory}, vol. 58, no. 4, pp. 2231--2236, Apr. 2012.
	\bibitem{Dinglifted} C. Ding, Z. Sun, and Q. Yan, ``The support designs of several families of lifted linear codes,'' \emph{Designs, Codes and Cryptography}, vol. 93, no. 6, pp. 1575--1595, Jun. 2025.

	\bibitem{DummitFoote} D. S. Dummit and R. M. Foote, \emph{Abstract Algebra}, 3rd ed. Hoboken, NJ, USA: Wiley, 2004.
	\bibitem{GorensteinZierler} D. Gorenstein and N. Zierler, ``A class of error-correcting codes in \(p^m\) symbols,'' \emph{Journal of the Society for Industrial and Applied Mathematics}, vol. 9, no. 2, pp. 207--214, Jun. 1961.
    \bibitem{HeRoos}
     X. He, ``Self-dual binary cyclic codes beyond the Hartmann--Tzeng
bound: Odd-shift blocks and Roos certificates,''
arXiv:2612.19093, 2026.
    \bibitem{Heng} Z. Heng and Q. Du, ``Binary self-dual cyclic codes with improved minimum distances beyond the square-root bound,''  arXiv:2612.22015v2 [cs.IT], https://doi.org/10.48550/arXiv.2612.22015, 2026.
	\bibitem{HeijneTop} B. Heijne and J. Top, ``On the minimal distance of binary self-dual cyclic codes,'' \emph{IEEE Transactions on Information Theory}, vol. 55, no. 11, pp. 4860--4863, Nov. 2009.
	\bibitem{Hocquenghem} A. Hocquenghem, ``Codes correcteurs d'erreurs,'' \emph{Chiffres}, vol. 2, pp. 147--156, Sept. 1959.
	\bibitem{HuffmanPless} W. C. Huffman and V. Pless, \emph{Fundamentals of Error-Correcting Codes}. Cambridge, U.K.: Cambridge University Press, 2003.
	\bibitem{KasamiTokura} T. Kasami and N. Tokura, ``On the weight structure of Reed--Muller codes,'' \emph{IEEE Transactions on Information Theory}, vol. IT-16, no. 6, pp. 752--759, Nov. 1970.
	\bibitem{LiuLiDing} H. Liu, C. Li, and C. Ding, ``Five infinite families of binary cyclic codes and their related codes with good parameters,'' \emph{Finite Fields and Their Applications}, vol. 91, Oct. 2023, Art. no. 102270.
	\bibitem{MacWilliamsSloane} F. J. MacWilliams and N. J. A. Sloane, \emph{The Theory of Error-Correcting Codes}. Amsterdam, The Netherlands: North-Holland, 1977.
	\bibitem{Plotkin} M. Plotkin, ``Binary codes with specified minimum distance,'' \emph{IRE Transactions on Information Theory}, vol. IT-6, no. 4, pp. 445--450, Sept. 1960.
	\bibitem{Prange} E. Prange, ``Cyclic error-correcting codes in two symbols,'' Air Force Cambridge Research Center, Cambridge, MA, USA, Tech. Note AFCRC-TN-57-103, Sept. 1957.
	\bibitem{Sun2023} Z. Sun, ``Several families of binary cyclic codes with good parameters,'' \emph{Finite Fields and Their Applications}, vol. 89, Aug. 2023, Art. no. 102200.
	\bibitem{SunLiDing} Z. Sun, C. Li, and C. Ding, ``An infinite family of binary cyclic codes with best parameters,'' \emph{IEEE Transactions on Information Theory}, vol. 70, no. 4, pp. 2411--2418, Apr. 2024.
	\bibitem{TangDing} C. Tang and C. Ding, ``Binary \([n,(n+1)/2]\) cyclic codes with good minimum distances,'' \emph{IEEE Transactions on Information Theory}, vol. 68, no. 12, pp. 7842--7849, Dec. 2022.

	\bibitem{WuSunDing}
	Y. Wu, Z. Sun, and C. Ding, ``Another infinite family of binary cyclic
	codes with best parameters known,'' \emph{IEEE Transactions on Information Theory},
	vol. 70, no. 6, pp. 4110--4116, Jun. 2024.

	\bibitem{WangTangDing}
	X. Wang, C. Tang, and C. Ding, ``Infinite families of cyclic and
	negacyclic codes supporting 3-designs,''
	\emph{IEEE Transactions on Information Theory},
	vol. 69, no. 4, pp. 2341--2354, Apr. 2023.

	\bibitem{WangEtAl} X. Wang, X. Song, D. Zheng, H. Chen, and C. Ding, ``Four constructions of self-dual binary cyclic codes with a lower bound on the minimum distances better than the square-root bound,'' \emph{IEEE Transactions on Information Theory}, early access, Dec. 3, 2026, doi: 10.1109/TIT.2026.3760007.

	\bibitem{XieChenDingSun}
	C. Xie, H. Chen, C. Ding, and Z. Sun, ``Self-dual negacyclic codes with
	variable lengths and square-root-like lower bounds on the minimum
	distances,'' \emph{IEEE Transactions on Information Theory},
	vol. 70, no. 7, pp. 4879--4888, Jul. 2024.
	\bibitem{XieChenYuan} C. Xie, H. Chen, and C. Yuan, ``Explicit cyclic and quasi-cyclic codes with optimal, best known parameters, and large relative minimum distances,'' \emph{IEEE Transactions on Information Theory}, vol. 70, no. 12, pp. 8688--8697, Dec. 2024.
	\bibitem{XiongComposite} M. Xiong, ``On cyclic codes of composite length and the minimum distance,'' \emph{IEEE Transactions on Information Theory}, vol. 64, no. 9, pp. 6305--6314, Sept. 2018.
	\bibitem{XiongZhang} M. Xiong and A. Zhang, ``On cyclic codes of composite length and the minimum distance II,'' \emph{IEEE Transactions on Information Theory}, vol. 67, no. 8, pp. 5097--5103, Aug. 2021.
	\bibitem{ZhengFangQiu} L. Zheng, W. Fang, and R. Qiu, ``New constructions of binary cyclic codes with both relatively large minimum distance and dual distance,'' \emph{IEEE Transactions on Information Theory}, vol. 72, no. 6, pp. 3716--3732, Jun. 2026.
\end{thebibliography}
\end{document}